# Evaluating foundational machine learning interatomic potentials on solid-state surface thermodynamics

Kyle Noordhoek[1], Christopher Akiki[1], Armand J. Lannerd[1], and Christopher J. Bartel[1*]

[1] University of Minnesota-Twin Cities, Department of Chemical Engineering and Materials Science, Minneapolis, MN 55455

* correspondence to cbartel@umn.edu

## Abstract

The development of foundation potentials (FPs) has accelerated high-throughput materials design and discovery by providing near-DFT accuracy at orders of magnitude lower computational cost. However, the zero-shot transferability of these bulk-trained potentials on surfaces remains an open question. In this work, we performed an extensive benchmark of the MACE family of FPs on surface thermodynamics across ~2,500 unique bulk oxide compositions, ~12,500 unique surface terminations, and ~1.35 million surface configurations. Bulk-trained FPs were found to generalize well to static estimates of surface energies, achieving mean absolute errors on the order of ~10 meV/$Å^2$ compared with DFT. When FPs were used to relax nonequilibrium surface structures, disagreements between the FP-predicted and DFT-calculated potential energy surfaces manifested in an underestimation of FP-relaxed surface energies, but average errors remained low. Beyond the energies of individual surface compositions, accurate surface thermodynamics depends on the ranking of competing surface structures originating from the same parent bulk structure. The mathematics of surface stability is such that small cleavage energy errors are magnified by small changes in surface composition. For the FPs tested here, errors in the transition chemical potential between competing surfaces were found to be on the order of ~1 eV, leading to large errors in predicted transition temperatures and oxygen pressures. When FPs were instead tasked with ranking stoichiometric surface reconstructions, where stability depends only on relative cleavage energies at fixed composition, FPs preserve the DFT-computed relative energy rankings with high fidelity. In summary, these results confirm the immediate utility of FPs as low-cost high-throughput screening tools but highlight the very high accuracies required for accurate surface phase transition predictions.

# 1. Introduction

Surfaces and interfaces dictate the performance of materials for catalytic [1], microelectronic [2,3], and energy storage applications [4]. Among solid-state materials, metal oxide surfaces play an important role in these applications [5–7], but their tendency to reconstruct at or near the surface complicates predicting their behavior under realistic operating conditions (e.g., temperature, oxygen pressure) [8–11].

The surface energy describes the thermodynamic consequence of cleaving a bulk material to expose a particular facet normal to the plane of cleavage. A facet alone does not uniquely define a surface as the position where the bulk is cleaved may lead to the exposure of different atomic species (i.e., “terminations”). In multicomponent systems, a surface is defined by a facet (e.g., [110]) and a termination (e.g., O-rich). Relative surface energies are used to describe the thermodynamic competition between surfaces [12,13], and the resulting surface phase diagrams can guide the selection of thermodynamic conditions for the growth of nanoscale systems (thin films, nanoparticles) or the operation of catalysts, where surface energetics dominate over bulk contributions [14,15].

First-principles methods, such as Density Functional Theory (DFT), are commonly used to obtain surface energies and assess the thermodynamic competition between plausible surfaces [16–19]. While this approach has led to good agreement with experimental measurements for well-defined systems [20–22], it is intrinsically limited in that one cannot know *a priori* which surfaces are thermodynamically relevant. Selecting surfaces of interest typically relies on chemical intuition that may overlook non-intuitive ground state morphologies including high Miller index facets or significant reconstructions [9,10,23–25]. These chemical and structural complexities create a vast configurational space that makes enumerating all possible surfaces and computing their energies with DFT computationally prohibitive.

The challenge of accelerating thermodynamic property prediction within computational materials science has rapidly evolved with the development of machine learning interatomic potentials (MLIPs) [26–28]. MLIPs learn the relationship between crystal structures and their DFT-computed energies and forces, offering near-DFT accuracy with the favorable linear $O(N)$ scaling of empirical potentials [29,30]. For surface science applications, specialized models have been shown to accelerate surface property prediction within specific materials systems [9,31–33]. For bulk systems, the development of largescale first-principles datasets, including Materials Project Trajectory (MPTraj) [34,35], Alexandria (Alex) [36], Open Materials 2024 (OMat/OMat24) [37], and Mat-PES [38], has enabled the training of foundation potentials (FPs) on the diverse chemical environments of bulk inorganic crystals [34,39–50]. Such potentials offer the promise of providing near-DFT accuracy across the periodic table at a fraction of the computational cost of DFT. While FPs have been benchmarked extensively on bulk structures [51–54], their performance on out-of-distribution systems (e.g., surfaces, interfaces) is limited [55,56].

Focassio et al. benchmarked the performance of early FPs (MACE-MP-0 [57], CHGNet-0.3.0 [34], and M3GNet [40]) for cleavage energy prediction [55]. Each of the three FPs they investigated were trained on the MPTraj dataset, containing 1,580,395 energies and 49,295,660 forces from ~146,000 near-equilibrium bulk inorganic materials composed from 89 elements. The authors preformed single-point energy evaluations (i.e., “static” predictions) on the DFT-relaxed structures of 1,497 unary metal surfaces across 73 elements [58]. They found that these potentials systematically underpredict cleavage energies with root mean squared errors (RMSEs) of ~30 $meV/Å^2$. The authors additionally compared FP performance to a moment tensor potential (MTP) [59] and NequIP [42] model trained on a more diverse set of structures, including molecular dynamics trajectory snapshots, defects, deformations, and surfaces for seven elements [30]. When all models were tested on held-out surfaces from the same seven elements, the authors observed that the MTP and NequIP models exhibited cleavage energy RMSEs at or below those of the bulk-trained FPs. The authors also investigated the effects of finetuning on the diverse subset of data available in [30] and achieved RMSE improvements of 37% in MACE-MP-0, the best performing model of the three FPs they evaluated. These results indicate that the diversity in the types of structures sampled within a training dataset largely affects the transferability of a given FP.

More recently, Mehdizadeh and Schindler assessed the residuals of static cleavage energy predictions for 19 FPs spanning diverse architectures trained on MPTraj, Alex, OMat24, or a combination of the three [56]. For a comprehensive summary of the contents of each training dataset, see the Supplemental Information of [56]. Briefly, while Alex expands near-equilibrium structural sampling by orders of magnitude relative to MPTraj, OMat24 uniquely incorporates off-equilibrium bulk configurations sampled across diverse potential energy landscapes. Mehdizadeh and Schindler benchmarked static predictive performance on a dataset of 36,718 surfaces that were cleaved from metallic bulk structures containing unary, binary, and ternary systems [60]. This dataset overcame a key limitation of [55] by adding multicomponent systems, however, these surfaces were limited to facets with a maximum Miller index of 1. Nevertheless, the authors found consistent underprediction across all potentials and concluded that training data diversity affects FP performance more than subtle architectural differences. The authors reported that top-performing FPs were usually those trained on the OMat24 dataset, with large-scale equivariant FPs (UMA-m-1p1-OMat24 [41], eSEN-30M-OMat24 [50], and EqiformerV2-OMat24 [37,49]) achieving the lowest cleavage energy errors. To highlight the effect of training data, they compared the performance of eSEN-30M trained on either MPTraj or OMat24 and observed that eSEN-30M-MP exhibits a five-fold degradation in median absolute percent error on cleavage energy. These results support the notion that structural diversity within the training dataset leads to better out-of-distribution performance.

These studies offer insight into the performance of FPs on stoichiometric metallic surfaces, but it remains unclear how these FPs generalize to predictions of off-stoichiometric non-metallic surfaces. In metallic systems, high electronic screening effectively mitigates long-range electrostatic disruptions at the surface [61], creating a “smoother” local potential energy surface (PES) for FPs to evaluate [62,63]. Conversely, metal oxides are characterized by their strong ionic character where the stacking of charged planes can lead to a diverging electrostatic potential at the surface [64]. This divergence leads to complex compensation mechanisms (e.g., surface reconstructions, stoichiometry changes) [65,66] that present a significantly more “rugged” PES for FPs to navigate. Since most FPs rely solely on atomic coordinates as inputs, their ability to implicitly or explicitly capture long-range electrostatics remains an active area for research [67–72]. Furthermore, whereas prior benchmarks focus on bond breaking (cleavage energy) using static evaluations, the thermodynamic stability of oxides under realistic operating conditions is governed by their relative surface energies and must account for the exchange of oxygen between the surface and the environment [8].

In this work, we present a comprehensive benchmark of the MACE family of FPs (MACE-MP-0, MACE-MPA-0, MACE-OMat-0) [39] on the thermodynamics of metal oxide surfaces. Leveraging the Open Catalyst 2022 (OC22) dataset [73], we assessed FP performance in three primary ways: (1) a static evaluation of ~1.35 million single-point calculations sampled from DFT relaxation trajectories, (2) a more realistic relaxation workflow designed to mimic the practical use of FPs for surface science, (3) a thermodynamically motivated assessment of relative surface energies between competing surface structures. Our findings reveal that while FPs exhibit low average errors on surface energies, small relative energy errors can compound when constructing oxide surface phase diagrams, leading to large uncertainties in surface stability predictions.

# 2. Methods

## 2.1 Thermodynamic Formalism for Surface Energetics

The stability of oxide surfaces is determined by their relative surface energies. Here, we follow the *ab initio* thermodynamic approach established by Reuter and Scheffler [8], which relates the 0 K DFT (or FP) computed total energies to finite temperature and pressure conditions.

### 2.1.1 Cleavage and Surface Energy

Cleavage energy ($\gamma_{\text{cleavage}}$) is defined as the energy penalty of separating a parent crystal along a specified crystallographic plane and is computed as the difference between the total internal energy of the slab, $E_{\text{slab}}$, and the total internal energy of the reference bulk, $E_{\text{bulk}}$, given the same number of atoms, $N$, as the slab. $\gamma_{\text{cleavage}}$ is typically reported per unit area, $A$, and calculated as:

$$\gamma_{\text{cleavage}} = \frac{E_{\text{slab}} - NE_{\text{bulk}}}{2A} \tag{1}$$

Here, and throughout, we assume a symmetric slab, leading to a factor of 2 in the denominator. To account for the non-stoichiometry inherent in oxide surfaces, we employ the grand canonical surface energy, $\gamma(T, p)$. By assuming the entropic contributions of the solid phases are negligible compared to the gas phase [8], the surface energy can be written as a function of the oxygen chemical potential, $\mu_{\text{O}}\left(T, p_{\text{O}_2}\right)$, at a given temperature, $T$, and oxygen partial pressure, $p_{\text{O}_2}$:

$$\gamma\left(T, p_{O_2}\right) = \frac{E_{\text{slab}} - NE_{\text{bulk}} - \Delta N_{\text{O}}\mu_{\text{O}}(T, p_{\text{O}_2})}{2A} \tag{2}$$

where $\Delta N_{\text{O}}$ represents the excess ($\Delta N_{\text{O}} > 0$) or deficiency ($\Delta N_{\text{O}} < 0$) of oxygen atoms on the surface relative to the stoichiometric bulk. For stoichiometric surfaces, $\Delta N_{\text{O}} = 0$, and the cleavage energies and surface energies are equivalent.

Assuming an ideal gas relationship, $\mu_{\text{O}}\left(T, p_{\text{O}_2}\right)$ is defined as:

$$\mu_{\mathrm{O}}\left(T, p_{\mathrm{O}_2}\right) = \mu_{\mathrm{O}}\left(T, p^{\mathrm{o}}_{\mathrm{O}_2}\right) + \frac{1}{2}\mathrm{R}T\ln\left(\frac{p_{\mathrm{O}_2}}{p^{\mathrm{o}}_{\mathrm{O}_2}}\right) \tag{3}$$

The temperature-dependent reference chemical potential, $\mu_{\mathrm{O}}\left(T, p^{\mathrm{o}}_{\mathrm{O}_2}\right)$, is calculated as the sum of the 0 K internal energy of oxygen, $\frac{1}{2}E_{O_2}$, and the temperature-dependent change in oxygen chemical potential, $\Delta\mu_{\mathrm{O}}(T, p^{\mathrm{o}}_{\mathrm{O}_2})$, which we obtain from Barin’s experimental thermochemical tables [74] at a reference pressure, $p^{\mathrm{o}}_{\mathrm{O}_2} = 1$ bar:

$$\mu_{\mathrm{O}}\left(T, p^{\mathrm{o}}_{\mathrm{O}_2}\right) = E_{\mathrm{O}} + \Delta\mu_{\mathrm{O}}\left(T, p^{\mathrm{o}}_{\mathrm{O}_2}\right) \tag{4}$$

Unless otherwise stated, we report surface energies computed at $T = 0$ K and $p_{\mathrm{O}_2} = 1$ bar.

### 2.1.2 Geometric Representation of Surface Stability

To facilitate the comparison of surface stability across unique surfaces cleaved from the same parent structure, we rearrange **Equation (2)** into a linear function of $\mu_{\mathrm{O}}$:

$$\gamma(\mu_{\mathrm{O}}) = -\frac{\Delta N_{\mathrm{O}}}{2A}\mu_{\mathrm{O}} + \frac{E_{\mathrm{slab}} - NE_{\mathrm{bulk}}}{2A} \tag{5}$$

We define the slope, $\Gamma_{\mathrm{O}}$, representing the surface oxygen density relative to the bulk, and by substituting **Equation (1)**, we obtain:

$$\gamma(\mu_{\mathrm{O}}) = \Gamma_{\mathrm{O}}\mu_{\mathrm{O}} + \gamma_{\mathrm{cleavage}} \tag{6}$$

$$\Gamma_{\mathrm{O}} = -\frac{\Delta N_{\mathrm{O}}}{2A} \tag{7}$$

**Equation (6)** expresses how $\gamma$ for a particular surface (facet and termination) responds to a change in $\mu_{\mathrm{O}}$ of the surrounding environment. At a given value of $\mu_{\mathrm{O}}$, the surface having minimal $\gamma$ is thermodynamically stable. As $\mu_{\mathrm{O}}$ changes, the surface having minimal $\gamma$ can also change. This transition between any two competing surfaces occurs at the intersection of their respective $\gamma(\mu_{\mathrm{O}})$ lines:

$$\gamma_1(\mu_{\mathrm{O}}) = \gamma_2(\mu_{\mathrm{O}}) \tag{8}$$

Substituting in **Equation (6)** and solving for the critical chemical potential, $\mu_{\mathrm{O}}^{\mathrm{crit}}$, where this transition occurs, yields:

$$\mu_{\mathrm{O}}^{\mathrm{crit}} = -\frac{\Delta\gamma_{\mathrm{cleavage}}}{\Delta\Gamma_{\mathrm{O}}} \tag{9}$$

where we have defined the relative differences in intercept and slope as:

$$\Delta\gamma_{\text{cleavage}} = \gamma_{\text{cleavage},1} - \gamma_{\text{cleavage},2} \tag{10}$$

$$\Delta\Gamma_{\text{O}} = \Gamma_{\text{O},1} - \Gamma_{\text{O},2} \tag{11}$$

For assessing the quality of FP-predicted phase diagrams, we computed the transition error, $\Delta\mu_{\text{O}}^{\text{crit}}$, defined by the difference between the FP-predicted transition point, $\mu_{\text{O,FP}}^{\text{crit}}$, and the DFT-computed transition point, $\mu_{\text{O,DFT}}^{\text{crit}}$:

$$\Delta\mu_{\text{O}}^{\text{crit}} = \mu_{\text{O,FP}}^{\text{crit}} - \mu_{\text{O,DFT}}^{\text{crit}} = \frac{\Delta\gamma_{\text{cleavage,DFT}} - \Delta\gamma_{\text{cleavage,FP}}}{\Delta\Gamma_{\text{O}}} \tag{12}$$

This result illustrates that relative cleavage energies between surfaces belonging to the same bulk parent ($\Delta\gamma_{\text{cleavage}}$) must be predicted with high accuracy to reproduce DFT-calculated surface phase diagrams because $\Delta\gamma_{\text{cleavage}}$ errors are magnified by differences in surface oxygen density ($\Delta\Gamma_{\text{O}}$). Physically, when competing surfaces have nearly identical surface oxygen densities (small $\Delta\Gamma_{\text{O}}$), their $\gamma(\mu_{\text{O}})$ lines are nearly parallel, so small $\Delta\gamma_{\text{cleavage}}$ errors lead to large errors in the predicted phase transition ($\Delta\mu_{\text{O}}^{\text{crit}}$). In contrast, when competing surfaces have significant differences in surface oxygen densities (large $\Delta\Gamma_{\text{O}}$), their $\gamma(\mu_{\text{O}})$ lines intersect at steeper angles, and $\Delta\mu_{\text{O}}^{\text{crit}}$ is less sensitive to $\Delta\gamma_{\text{cleavage}}$ errors. Because $\mu_{\text{O}}^{\text{crit}}$ is related to $T$ and $p_{\text{O}_2}$ through **Equation (3)**, we can relate $\Delta\mu_{\text{O}}^{\text{crit}}$ to errors in the predicted range of $T$ and $p_{\text{O}_2}$ where a surface is predicted to be thermodynamically stable.

To illustrate this analysis, we show a surface phase diagram for $\text{RuO}_2(110)$ in **Figure 1a**. Considering three terminations ($\text{O}^{\text{cus}}$ with $\Delta N_{\text{O}} > 0$, $\text{O}^{\text{bridge}}$ with $\Delta N_{\text{O}} = 0$, and Ru with $\Delta N_{\text{O}} < 0$), we find that $\text{RuO}_2(110)$-Ru is unstable for $\mu_{\text{O}} \in [-2, 0.5]$, $\text{RuO}_2(110)$-$\text{O}^{\text{bridge}}$ is stable for $\mu_{\text{O}} \in [-2, -0.7]$, and $\text{RuO}_2(110)$-$\text{O}^{\text{cus}}$ is stable for $\mu_{\text{O}} > -0.7$ eV. In **Figure 1b**, we show an illustrative example of how $\Delta\gamma_{\text{cleavage}}$ errors lead to $\mu_{\text{O}}^{\text{crit}}$ errors. In this illustration, the FP overestimates $|\Delta\gamma_{\text{cleavage}}|$ compared with DFT, predicting the oxygen-rich termination (sloped line) to be too stable relative to the stoichiometric termination (flat line). This leads to an FP-predicted transition from the stoichiometric to the oxygen-rich termination at lower $\mu_{\text{O}}$ than is predicted by DFT.

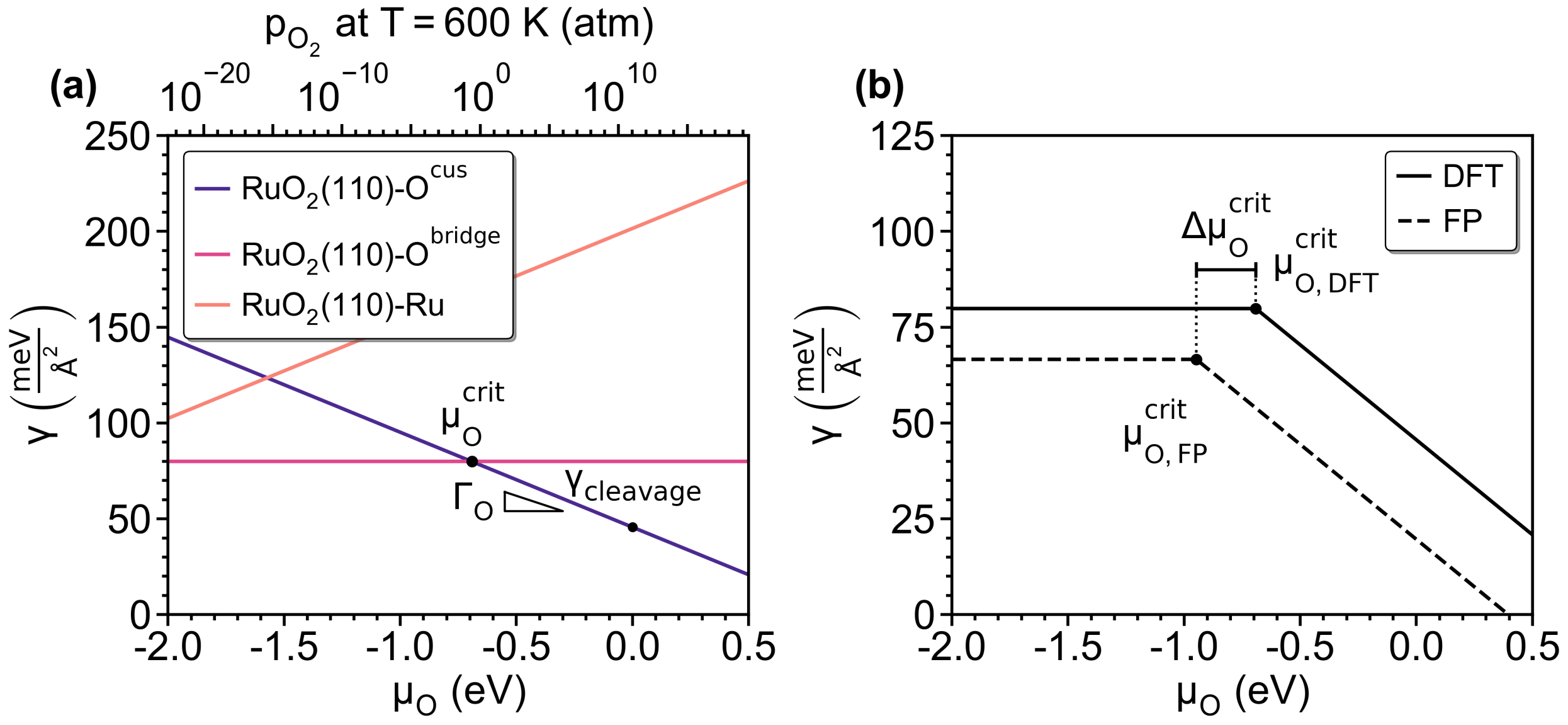

**Figure 1: a)** Surface energies, $\gamma(\mu_O)$, of the oxygen-rich $RuO_2(110)$-$O^{cus}$, stoichiometric $RuO_2(110)$-$O^{bridge}$, and oxygen-deficient $RuO_2(110)$-Ru surfaces as a function of $\mu_O$. The top *x*-axis displays the $p_{O_2}$ at $T = 600$ K that results from the $\mu_O$ depicted on the bottom *x*-axis. The transition point where the thermodynamically stable termination switches between $O^{cus}$ and $O^{bridge}$ is indicated by $\mu_O^{crit}$. For illustration, the cleavage energy, $\gamma(\mu_O = 0)$, and surface oxygen density ($\Gamma_O$) are indicated for $O^{cus}$. **b)** Illustrating how $\Delta\gamma_{cleavage}$ errors lead to $\mu_O^{crit}$ errors, $\Delta\mu_O^{crit}$. DFT-computed (solid) and fictitious FP-predicted (dashed) $\gamma(\mu_O)$ of the thermodynamically stable termination for the (110) facet. Graphical interpretations of both the DFT-computed transition point, $\mu_{O,DFT}^{crit}$, and FP-predicted transition point, $\mu_{O,FP}^{crit}$, are annotated along with $\Delta\mu_O^{crit}$.

### 2.1.3 Mapping Chemical Potential Errors to Physical Operating Conditions

$\Delta\mu_O^{crit}$ quantifies the error in the predicted phase boundary between two surfaces. Here, we describe how this error in $\mu_O$ can be related to an error in $T$ at constant $p_{O_2}$ or $p_{O_2}$ at constant $T$.

At a fixed $T$, substituting **Equation (3)** for the critical values expressed in **Equation (12)** yields:

$$\Delta\mu_{\mathrm{O}}^{\mathrm{crit}} = \mu_{\mathrm{O,FP}}^{\mathrm{crit}} - \mu_{\mathrm{O,DFT}}^{\mathrm{crit}} = \frac{1}{2}\mathrm{R}T \ln\left(\frac{p_{\mathrm{O_2,FP}}}{p_{\mathrm{O_2,DFT}}}\right) \tag{13}$$

where $p_{O_2,FP}$ and $p_{O_2,DFT}$ are the partial pressures associated with a transition between terminations predicted by the FP and DFT, respectively. Rearranging **Equation (13)** to isolate the pressure ratio yields:

$$\frac{p_{\mathrm{O_2,FP}}}{p_{\mathrm{O_2,DFT}}} = \mathrm{e}^{\left(\frac{2\Delta\mu_{\mathrm{O}}^{\mathrm{crit}}}{\mathrm{R}T}\right)} \tag{14}$$

Analogously, at fixed $p_{\mathrm{O}_2}$, $\Delta\mu_{\mathrm{O}}^{\mathrm{crit}}$ manifests as a shift in the predicted transition temperature, $\Delta T = T_{\mathrm{FP}} - T_{\mathrm{DFT}}$, and is defined by the following integral:

$$\Delta\mu_{\mathrm{O}}^{\mathrm{crit}} = \mu_{\mathrm{O,FP}}^{\mathrm{crit}} - \mu_{\mathrm{O,DFT}}^{\mathrm{crit}} = \int_{T_{\mathrm{DFT}}}^{T_{\mathrm{FP}}} \left( \frac{\delta\mu_{\mathrm{O}}^{\mathrm{crit}}\left(T, p_{\mathrm{O}_2}\right)}{\delta T} \right)_{p_{\mathrm{O}_2}} \mathrm{d}T \tag{15}$$

Which we approximate by evaluating the partial molar entropy of oxygen, $\mathrm{s}_{\mathrm{o}} = -\frac{\delta\mu_{\mathrm{o}}}{\delta T}$. At a reference oxygen partial pressure of $p_{O_2}^{o}$ = 1 bar, we can obtain $\mathrm{s}_{\mathrm{o}}(p_{O_2}^{o})$ as the slope of a linear fit to Barin’s experimental thermochemical data for oxygen (see **Supplemental Information Figure 1**) [74]:

$$\mu_{\mathrm{O}}(\mathrm{T}, p_{\mathrm{O}_2}^{\mathrm{o}}) \approx -s_O\left(p_{O_2}^{o}\right)T + h_O\left(p_{O_2}^{o}\right), \qquad s_O\left(p_{O_2}^{o}\right) = -1.276\,\frac{meV}{K} \tag{16}$$

The partial molar entropy at other oxygen partial pressures can then be estimated using the ideal gas relationship:

$$-s_O\left(p_{\mathrm{O}_2}\right) = -\mathrm{s}_{\mathrm{O}}\left(p_{\mathrm{O}_2}^{\mathrm{o}}\right) + \frac{1}{2}\mathrm{R}\ln\left(\frac{p_{\mathrm{O}_2}}{p_{\mathrm{O}_2}^{\mathrm{o}}}\right) \tag{17}$$

This removes the temperature-dependence of $\mathrm{s}_{\mathrm{o}}$, resulting in a simplification of **Equation (15)** to:

$$\Delta\mu_{\mathrm{O}}^{\mathrm{crit}} \approx -\mathrm{s}_{\mathrm{O}}\left(p_{\mathrm{O}_2}\right)\Delta T \tag{18}$$

Solving for the predicted temperature error gives:

$$\Delta T \approx \frac{\Delta\mu_{\mathrm{O}}^{\mathrm{crit}}}{-\mathrm{s}_{\mathrm{O}}\left(p_{\mathrm{O}_2}\right)} \tag{19}$$

$\Delta T$ and $\frac{p_{\mathrm{O}_2,\mathrm{FP}}}{p_{\mathrm{O}_2,\mathrm{DFT}}}$ are used to translate $\Delta\mu_{\mathrm{O}}^{\mathrm{crit}}$ into experimentally relevant quantities.

## 2.2 Energy Compatibility

For an energy difference to be meaningful, the compared energies must reflect a consistent physical description of the underlying PES. Different pseudopotentials, Hubbard U corrections, and/or exchange-correlation functionals introduce incompatible energy offsets [75], which FPs learn from their training data. Therefore, absolute quantities (e.g., $E_{\mathrm{slab}}$, $E_{\mathrm{bulk}}$) are not comparable across FPs trained on data with incompatible settings. However, relative thermodynamic quantities (e.g., $\gamma$) are comparable, provided all absolute energy inputs are computed compatibly. In this work, we consider FPs trained on three different data sources – MPTraj (MACE-MP-0), Alex (MACE-MPA-0), and OMat24 (MACE-OMat-0). OMat24 was generated using DFT settings that are incompatible with MPTraj and Alex, therefore absolute energies from MACE-OMat-0 cannot be compared to those from MACE-MP-0 or MACE-MPA-0. For all FP-computed relative quantities that follow, we utilized oxygen reference chemical potentials provided by their respective repositories (i.e. the OMat repository or the Materials Project) which have been computed using consistent DFT settings. All analyses in this work are made only for relative quantities or compatibly computed absolute quantities.

## 2.3 Dataset Curation

The surface configurations and $E_{\text{slab}}$ for this benchmark were sourced from the OC22 dataset [73], specifically the S2EF (Structure to Energy and Forces) and IS2RE (Initial Structure to Relaxed Energy) relaxation trajectories available for download on the official FAIRChem repository [76]. We filtered all available surfaces to those that do not contain adsorbates on the surface. To ensure access to standardized data for the parent bulk structures, we restricted the clean surfaces to those cleaved from the 3,399 bulk structures that had valid Materials Project IDs (MPIDs). This process yielded a chemically and structurally diverse dataset comprised of 2,768 unique compositions spanning 8,971 facets with maximum Miller indices up to 3, and 14,286 unique terminations. When combined, the full relaxation trajectories comprise 1,560,779 configurations with DFT energies, providing a comprehensive sampling of the PES.

To compute $\gamma$, $E_{\text{slab}}$ and $E_{\text{bulk}}$ must be compatible. To ensure this, we recomputed $E_{\text{bulk}}$ for the 3,399 unique MPIDs identified above using DFT settings compatible with the calculation procedure outlined by OC22 [73]. We queried conventional unit cells using the Materials Project API [35,77,78] and preformed DFT calculations using the Vienna Ab Initio Simulation Package [79,80] (VASP) and the projector augmented wave [81,82] (PAW) method. We performed structural relaxation within the generalized gradient approximation (GGA) using the Perdew-Burke-Ernzerhof (PBE) exchange-correlation functional [83] and a plane wave energy cutoff of 520 eV. Version 5.4 of the PBE PAW pseudopotentials were used in accordance with [84]. We set convergence criteria to $10^{-6}$ eV for electronic optimizations and 0.03 eV/Å for ionic relaxations. We employed a $\Gamma$-centered k-point mesh with a density of $\frac{30}{a_i} \times \frac{30}{b_i} \times \frac{30}{c_i}$ and applied Hubbard U corrections [85] to transition metal species consistent with the standardized values reported by the Materials Project and adopted by OC22 [73,78]. Following this, 3,239 of the initial 3,399 reference bulk structures reached convergence while the 160 non-converged bulk structures and their associated slabs were removed from our evaluation dataset. For a comparison of our recomputed $E_{\text{bulk}}$ and $E_{\text{bulk}}$ obtained by querying Materials Project, see **Supplemental Information Figure 2**. These DFT settings are compatible with those used to generate the OMat dataset which allows for absolute quantities to be compared between the two.

We note that in accordance with best practices for computing surface energetics established by Sun and Ceder [86], it is recommended to reorient the bulk reference cell to match the periodicity of each specific facet to avoid spurious divergence in $\gamma$. However, such effects are inherently thickness-dependent and have been shown by Sun and Ceder to diminish as slabs become thinner, due to the factor $N$ in **Equation (2)**. We confirmed through a random selection of several bulk structures that the effect of reorientation on $E_{\text{bulk}}$, and consequently $\gamma$, is negligible for the slab thicknesses utilized in this benchmark (see **Supplemental Information Figure 3** and **Figure 4**).

Therefore, we maintain a single consistent bulk reference for each unique MPID across all facets to simplify the thermodynamic comparison.

Finally, to ensure the integrity of the benchmark, we implemented a multi-stage filtering protocol beginning with a force-convergence check on the final frame of each DFT relaxation trajectory. Specifically, we excluded an entire trajectory if any per-atom forces in the final configuration exceeded the 0.05 eV/Å threshold established by OC22 [67]. This initial filter removed trajectories that reached maximum step limits without converging or those where high interatomic forces caused structural divergence. In the subsequent stages, we applied a modified Z-score analysis (Z = 5.0) to the DFT surface energies of all steps in the remaining relaxation trajectories, followed by a local rolling median filter within each individual relaxation trajectory. For the local rolling median filter, a window of 3 relaxation steps and a median $\gamma$ threshold of 50 $meV/Å^2$ were used. These statistical filters were used to identify outliers where the DFT surface energies of individual steps deviated significantly from either the global dataset distribution or from the surface energies of surrounding steps despite possessing seemingly reasonable geometries. In the absence of detailed electronic convergence logs, we speculate that these points represent frames with poor self-consistent field convergence, rendering them less physically meaningful for benchmarking. Any configuration flagged as an outlier during these stages was also excluded from all subsequent relaxation analyses to prevent unphysical starting points from biasing model performance metrics. After applying these filters, the final dataset comprises 2,489 compositions, 8,010 facets, 12,581 terminations, and 1,353,096 single-point configurations. Since the MACE-MP-0, MACE-MPA-0, and MACE-OMat-0 FPs were not trained on any portion of the OC22 dataset, this study constitutes a rigorous zero-shot transferability test of these potentials.

## 2.4 Surface Evaluation Workflows and Structural Sensitivity

To comprehensively evaluate the robustness of the MACE-MP-0, MACE-MPA-0, and MACE-OMat-0 FPs, we employed a multi-stage evaluation workflow that distinguishes between the prediction of single-point (static) energies and the ability to navigate the PES during relaxation.

### 2.4.1 Static Pipeline

The first stage of our evaluation involves static energy predictions on the 1,353,096 single-point calculations sampled from DFT surface relaxation trajectories, as well as static energy predictions on the 3,239 DFT-relaxed bulk reference structures. This allowed us to benchmark FP surface energies across the ground-truth relaxation pathway, therefore establishing a baseline for comparing relaxation performance.

### 2.4.2 Evaluating Static Force Errors

To better understand the baseline performance of FPs on surfaces, we examined per-atom force errors and first nearest-neighbor cation-oxygen coordination as a function of distance from the solid/vacuum interface (i.e., “depth”) using static predictions on DFT-relaxed slab structures. Here, we explicitly define the depth of an atom as the minimum distance along the surface normal between that atom and the outermost atom at either solid/vacuum interface. By using only the converged slab structures, we ensure any depth-dependent trends in FP force errors reflect FP performance rather than significant variations in the magnitude of DFT-computed forces. We filtered the DFT-relaxed slabs to be at least 10 Å thick, where thickness is measured as the distance along the surface normal between the two outermost atoms. This allowed us to probe FP force errors up to a maximum depth of 5 Å, where atoms are expected to recover bulk-like first nearest-neighbor coordination. The application of this filter yields 9,913 slabs (2,314 bulk compositions) with a total of 664,558 atoms summed across a depth of 5 Å from either solid/vacuum interface. We evaluated the errors between FP and DFT forces by grouping atoms into 0.25 Å depth intervals ranging from either solid/vacuum interface to a maximum depth of 5 Å. The mean per-atom $L_2$ force error was then computed from all atoms within each respective bin:

$$\overline{\|\Delta \mathbf{F}\|_2} = \frac{1}{n_{atoms}} \sum_{i=1}^{n_{atoms}} \left\| \boldsymbol{F}_{i,FP} - \boldsymbol{F}_{i,DFT} \right\|_2 \tag{20}$$

To probe the relationship between local force errors and cation-oxygen (*M*-O) coordination, we developed a systematic measure of undercoordination in surface structures relative to their parent bulk structures. To determine the first nearest-neighbor coordination, we defined an *M*-O bond cutoff independently for each unique parent bulk structure as 1.4× its shortest *M*-O bond distance. The coordination number (CN) of a cation within each slab was then computed as the number of O atoms within its respective parent bulk cutoff. Each cation CN was then normalized by the mean CN of the same element in its parent bulk structure, and the normalized fractions were averaged within each depth bin.

### 2.4.3 Relaxation Pipelines

To evaluate how static force discrepancies affect relaxation, we move beyond single-point evaluations to relaxation trajectories. For slab relaxation, the internal atomic positions were allowed to relax while the lattice parameters were fixed. For bulk relaxation, all degrees of freedom were allowed to relax. Atomic positions were relaxed until the max force was less than 0.03 eV/Å. Structures that could not reach this level of convergence within 1,500 ionic steps were discarded from the analysis.

We further investigated FP PESs by initializing slab relaxations from either the unrelaxed initially cleaved slab structure (“initial” state) or the DFT equilibrium slab structure (“final” state). Energetic discrepancies between the end-states of these two pathways and DFT reveal the extent to which FP minima deviate from the DFT reference. By comparing the end states of both FP trajectories, we determined the consistency of FP relaxation when starting from different initial configurations. Following the exclusion of slab structures that did not converge, the relaxation datasets consisted of 13,023 unique terminations used for the initial relaxation workflow and 13,007 unique terminations used for the final relaxation workflow. The surface energies for either relaxation pipeline were computed using compatible bulk energies from FP-relaxed bulk reference structures. The $\gamma$ errors were computed by comparing the FP surface energies of FP equilibrium slab configurations to the DFT surface energies of DFT equilibrium slab configurations. The resulting surface energies from the initial state relaxations were used to construct surface phase diagrams (**Section 2.1.2**). These choices are meant to mimic a realistic surface science application of FPs, where the bulk equilibrium structures have been computed with DFT, but the slab structures are unknown.

### 2.4.4 Stoichiometric Surface Reconstructions

We assessed the ability of each FP to maintain correct relative energy rankings by evaluating the MACE family of FPs on stoichiometric perovskite oxide reconstructions available from Mochizuki et. al. [10]. Mochizuki et. al. used *ab initio* evolutionary structure search to obtain nonpolar stoichiometric reconstructions for the (001) surfaces of $KNbO_3$ ($Pm\bar{3}m$), $KTaO_3$ ($Pm\bar{3}m$), $BaZrO_3$ ($Pm\bar{3}m$), $BaTiO_3$ ($Pm\bar{3}m$), $SrTiO_3$ ($Pm\bar{3}m$), $CaTiO_3$ (*Pbnm*), $NaTaO_3$ (*Pbnm*), $YAlO_3$ (*Pbnm*), $LaAlO_3$ (*Pbnm*), and $LaGaO_3$ (*Pbnm*). They found four distinct surface reconstructions (cation exchange, checker, stripe, and zigzag) present for each system. We performed both static predictions and relaxations on each reconstructed slab starting from the DFT equilibrium configurations made available by the authors. In order to obtain parent bulk structures, we queried Materials Project for structures matching the previously listed compositions and symmetries. A $LaAlO_3$ bulk structure with *Pbnm* symmetry could not be obtained through the Materials Project, therefore $LaAlO_3$ and its associated (001) reconstructions were removed from our analysis. Static predictions (**Section 2.4.1**) and relaxations (**Section 2.4.3**) for parent bulk structures and slab structures were performed in accordance with the details provided previously. Through the use of stoichiometric reconstructions, we further isolate the impact of surface coordination on model accuracy by eliminating compositional dependencies.

## 3. Results and Discussion

Evaluating how bulk-trained foundation potentials (FPs) translate to out-of-distribution surface environments is essential for establishing their reliability for computational surface science. To address this, we computed the surface energetics of metal oxides using DFT reference data from the Open Catalyst 2022 (OC22) dataset. By focusing our benchmark on the MACE family of FPs (MACE-MP-0, MACE-MPA-0, and MACE-OMat-0), we isolate the effect that varying training data has on out-of-distribution model performance rather than the effect of varying architecture, which has been shown in prior cleavage energy benchmarks to be less significant [55,56].

### 3.1 Static Predictions

We begin our discussion with the residuals of FP single-point surface energies, shown in **Figure 2a**, which have been computed at each step along the DFT relaxation trajectories of the OC22 slabs (**Section 2.3**). A schematic representation of the static prediction pipeline used to generate these distributions (**Section 2.4.1**) is illustrated in **Figure 2b**.

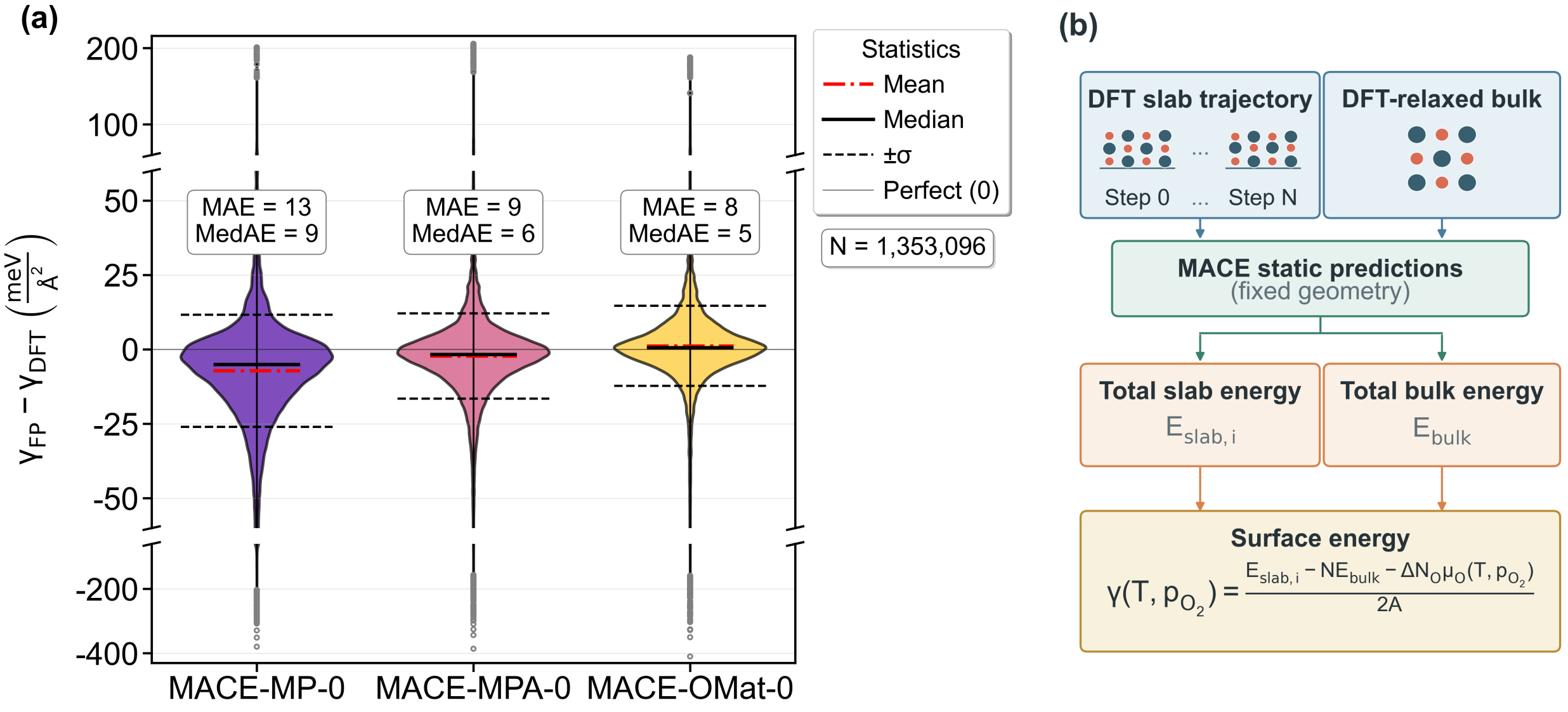

**Figure 2: a)** Residual distributions for static $\gamma$ predictions of MACE FPs trained using MPTraj (MP), MPTraj + Alex (MPA), and OMat. The width of each violin is proportional to the number of data points that exhibit a given error. The mean and median of the residual distributions are indicated by the dot-dashed red line and solid black line, respectively, and one standard deviation from the mean is indicated by the black dashed lines. The mean absolute error (MAE) and median absolute error (MedAE) are shown above each distribution. The number of configurations evaluated (N) is shown below the legend. **b)** A schematic representation of the static prediction workflow used to generate the distributions shown in **(a)**. Static predictions were performed using each FP on each individual step of the DFT relaxation trajectory for the slab and for the final step of the DFT-relaxed bulk. The resulting $E_{slab}$ and $E_{bulk}$ were used to compute $\gamma$ of each step at T = 0 K, $p_{O_2}$ = 1 bar.

In **Figure 2a**, we summarize the residual distributions of FP single-point surface energies across 1,353,096 DFT relaxation steps, evaluated across three MACE FPs. MACE-MP-0 exhibits the broadest error distribution ($\pm\sigma$), and the majority of errors lie below zero, indicating a systematic underprediction of surface energies relative to DFT. MACE-MPA-0 exhibits a tighter error distribution and improved agreement with DFT, reducing the MAE by 31%, and exhibiting a smaller underprediction bias compared with MACE-MP-0. MACE-OMat-0 achieves the tightest error distribution and lowest absolute errors. The positions of the mean and median, centered slightly above the zero line, indicate a slight overprediction of surface energies on average.

The systematic underprediction of surface energies observed in both MACE-MP-0 and MACE-MPA-0 agrees with previously reported underpredictions of cleavage energies [55,56] and is consistent with the known “zeroth-order (energy) softening” phenomena reported for FPs trained predominantly on near-equilibrium structures [37,52]. For surfaces, we hypothesize that energy softening may manifest in overpredicting the stability of undercoordinated atoms at the solid/vacuum interface. In the context of this work, the underprediction is shown to be most prevalent in MACE-MP-0, trained exclusively on MPTraj consisting of bulk DFT relaxation trajectories concentrated in low-energy, fully coordinated states. Incorporating a subset of Alex into the training of MACE-MPA-0 introduces several orders of magnitude more data that includes more chemically diverse and slightly higher energy structures. This enhanced structural and chemical sampling likely accounts for the ~30% reduction in MAE and MedAE relative to MACE-MP-0. However, because the structures in Alex remain largely near-equilibrium, MACE-MPA-0 still exhibits some underprediction bias.

Contrary to the other two models, MACE-OMat-0 does not exhibit systematic underprediction. This is likely due to the inclusion of off-equilibrium configurations in OMat24, generated through atomic rattling and molecular dynamics [37]. While surface configurations are not included in OMat24, the inclusion of bulk off-equilibrium structures improves FP performance on the distorted, symmetry-broken atomic environments characteristic of surfaces. Because OMat24 and OC22 have compatible energies, we compared the absolute errors of MACE-OMat-0 on bulk and slab structures and found that $E_{\text{slab}}$ errors (MAE = 8 meV/atom) are only slightly larger than $E_{\text{bulk}}$ errors (MAE = 5 meV/atom) (**Supplemental Information Figure 5**). This indicates that the lingering $\gamma$ errors shown for MACE-OMat-0 in **Figure 2a** are not due to systematic misprediction of $E_{\text{slab}}$.

Overall, the observed range of MAEs and MedAEs represent only a small fraction of the mean (100 meV/$Å^2$) and median (87 meV/$Å^2$) DFT surface energies in this dataset. From this, we conclude that bulk-trained FPs achieve high accuracies on static $\gamma$ predictions, with performance improving as the training data expands to include off-equilibrium bulk configurations. While instructive, static energy evaluations as done for **Figure 2** are not a typical use case for FPs. In practice, FPs are deployed as force calculators to drive structural relaxations, where accurate PES gradients are required. Inaccuracies in the FP PES gradient will manifest as force errors. To evaluate inaccuracies in the FP PES and examine the previously speculated connection between FP errors and atomic undercoordination, we computed depth-dependent force errors (**Figure 3a**) alongside first nearest-neighbor cation-oxygen coordination (**Figure 3b**) for converged DFT slab configurations (**Section 2.4.2).**

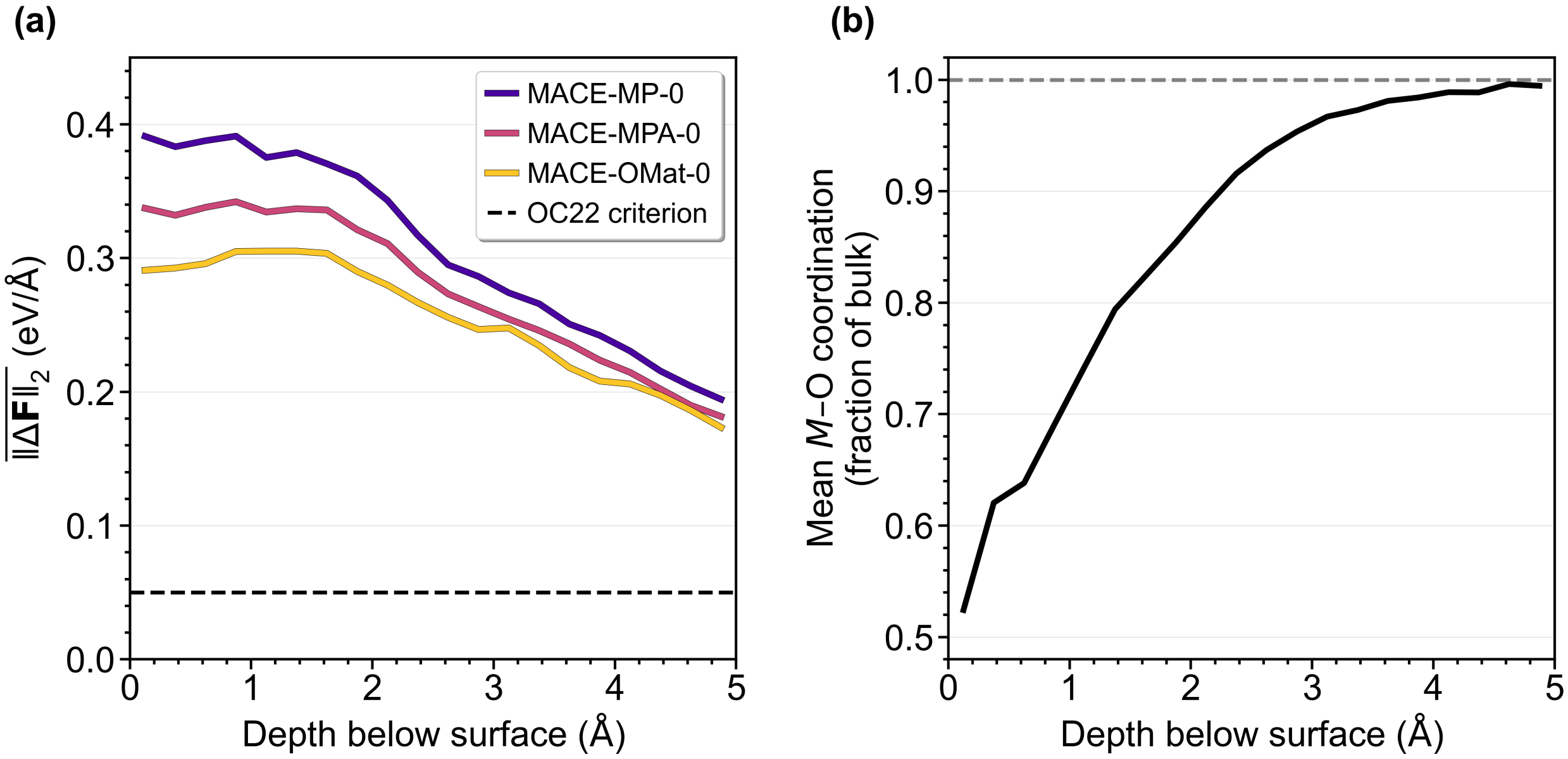

**Figure 3: a)** Mean per-atom $L_2$ force error for MACE-MP-0, MACE-MPA-0, and MACE-OMat-0, relative to DFT, on the converged final frames of DFT slab relaxations. This analysis was restricted to the 9,913 slabs that are at least 10 Å thick. The OC22 convergence threshold is shown as a black dashed line as a visual reference. **b)** First-shell cation–oxygen coordination versus depth for the same slabs. The gray dashed line indicates mean cation-oxygen

coordination in corresponding parent bulk structures. Both panels depict rolling averages, where the depth is binned in 0.25 Å intervals.

In **Figure 3a**, we show the mean per-atom $L_2$ force error across all atoms within 0.25 Å depth intervals ranging from the solid/vacuum interface to a depth of 5 Å. All FPs exhibit significantly higher force errors near the solid/vacuum interface than in the bulk, and the relative performance of each FP matches the performance hierarchy depicted in **Figure 2a**. In **Figure 3b**, we plot the mean of the first nearest-neighbor cation-oxygen coordination normalized to the coordination numbers in their corresponding parent bulk structures. Near the solid/vacuum interface, cation coordination decreases to 52% of the bulk coordination before recovering asymptotically to near 100% beyond 4.5 Å of depth. Comparing the depth-dependent force errors against cation-oxygen coordination reveals a clear physical correlation between atomic undercoordination and PES gradient errors. Throughout the first 2 Å of depth, where cation-oxygen coordination is below ~85% of its bulk reference, force errors plateau at elevated values for all three FPs. At depths greater than 2 Å, as cation-oxygen coordination increases toward bulk-like coordination, force errors decrease with increasing depth. Notably, while cation-oxygen coordination is bulk-like by 4.5 Å, force errors continue to decrease through 5 Å without plateauing. Furthermore, the performance gap between FPs varies strongly with depth. At the solid/vacuum interface, the performance gap between MACE-OMat-0 and MACE-MP-0 is much larger than in the bulk-like region. This narrowing gap indicates that while all FPs perform more similarly in bulk-like environments, including non-equilibrium configurations during training has a larger beneficial effect on force errors at the undercoordinated surface.

Importantly, we find that even in the deepest evaluated interval, the mean force errors are several times the ionic convergence criteria used by OC22 [73]. These error magnitudes indicate that these DFT-relaxed geometries are not minima on the FP-predicted PES. Instead, FP relaxations starting from these configurations would lead to additional atomic displacements, with the largest residual forces acting on atoms within 2 Å of the solid/vacuum interface.

## 3.2 Relaxation Performance

To assess how inaccuracies in the local PES may lead to compounding errors during structural relaxation, we performed slab relaxations starting from unrelaxed, initially cleaved surface configurations. This choice is meant to mirror practical computation workflows where equilibrium slab geometries are unknown and initial slab geometries are generated by cutting relaxed bulk structures along a 2D plane. For consistency in determining surface energies, DFT-relaxed bulk structures were relaxed using each FP. Surface energies were computed using FP or DFT energies from their corresponding equilibrium bulk and slab structures. The resulting $\gamma$ errors are shown in **Figure 4a** with a schematic representation of the relaxation pipeline used to generate them (**Section 2.4.3**) shown in **Figure 4b**.

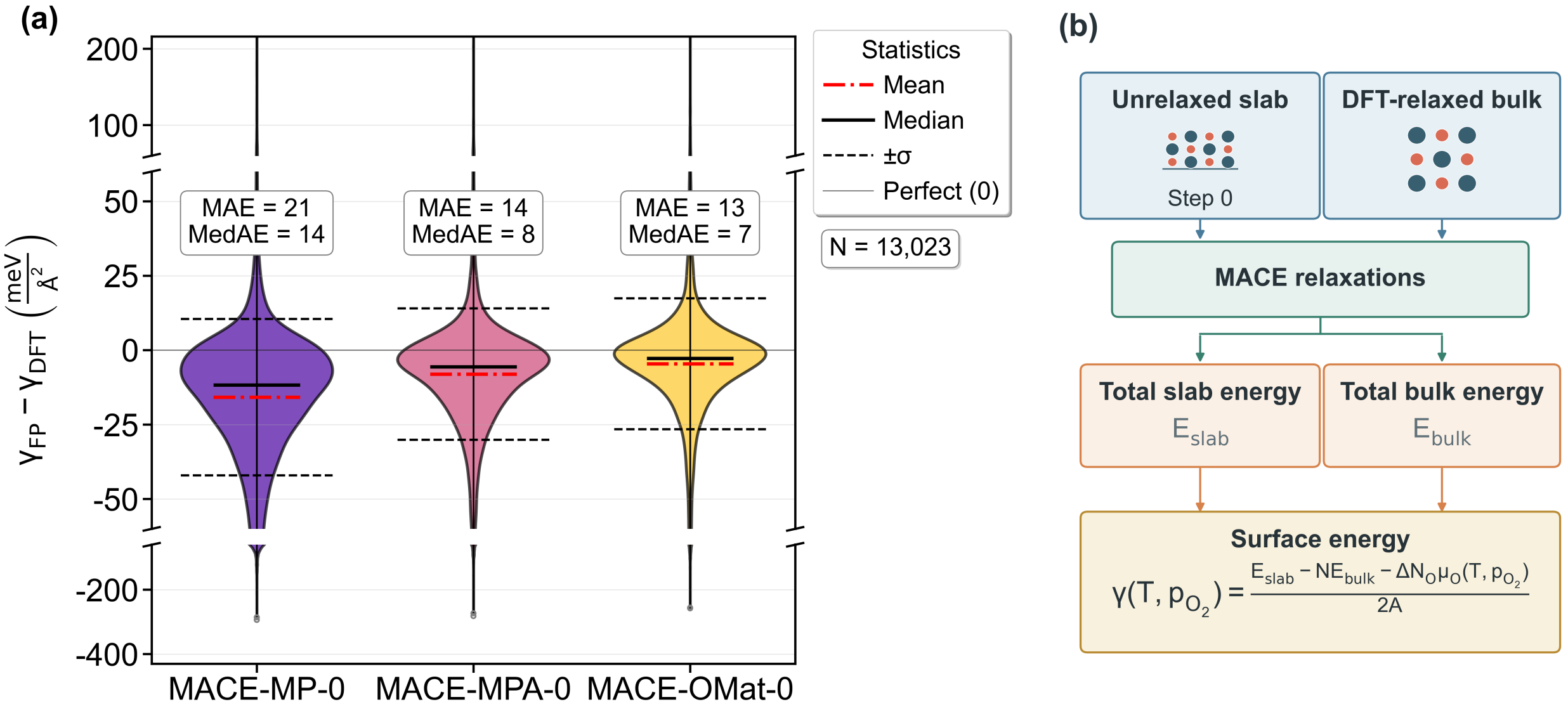

**Figure 4: a)** Residual distributions for relaxed $\gamma$ predictions of MACE FPs trained using MPTraj (MP), MPTraj + Alex (MPA), and OMat. The width of each violin is proportional to the number of data points that exhibit a given error. The mean and median of the residual distributions are indicated by the dot-dashed red line and solid black line respectively, and one standard deviation from the mean is indicated by the black dashed lines. The mean absolute error (MAE) and median absolute error (MedAE) are shown above each distribution. The number of configurations evaluated (N) is shown below the legend. **b)** A schematic representation of the relaxation workflow used to generate the distributions shown in **(a)**. Relaxations were performed using each model starting from the first step of the DFT relaxation trajectory for the slab and for the final step of the DFT-relaxed bulk. The resulting $E_{slab}$ and $E_{bulk}$ predictions were used to compute $\gamma$ at T = 0 K, $p_{O_2}$ = 1 bar.

In **Figure 4a**, we summarize the residual distributions of relaxed surface energies across 13,023 unique surface terminations, evaluated across three MACE FPs. MACE-MP-0 exhibits the broadest error distribution, and the majority of errors lie below zero, indicating a systematic underprediction of surface energies for the FP equilibrium slab relative to DFT. MACE-MPA-0 exhibits a tighter error distribution and improved agreement with DFT relative to MACE-MP-0, while still exhibiting systematic underprediction. Again, MACE-OMat-0 achieves the lowest absolute errors and tightest error distribution. In contrast to the static predictions shown in **Figure 2**, the mean and median errors are centered slightly below the zero-reference line, indicating an average underprediction of relaxed surface energies. The relative performance hierarchy between FPs remains consistent with static predictions (**Figure 2a**) although evaluated FPs exhibit ~56-63% increases in MAE relative to static predictions.

To understand the significant increase in errors moving from static to relaxation predictions, we probed the associated PES. Forces are computed as the negative gradient of the PES ($\mathbf{F} = -\nabla E$), and force errors manifest in FP equilibrium structures deviating significantly from DFT equilibrium structures. To probe this, we compared the thickness of FP and DFT equilibrium slabs (**Supplemental Information Figure 6a**), finding median absolute percent errors (MedAPE) of ~1.5% for all models. To identify the origin of thickness variations, we computed the depth-dependent root-mean-squared displacements (RMSD) associated with FP equilibrium slabs compared with their DFT equilibrium counterparts (**Supplemental Information Figure 6b**). Again, we found the largest deviation for atoms near the solid/vacuum interface, with RMSDs for near-surface atoms being more than twice as large as bulk-like atoms for all three FPs.

While the incorporation of non-equilibrium structures leads to better $\gamma$ prediction, we find that FP-driven relaxations result in underpredicted energetic minima relative to DFT on average. These underpredictions are more significant than they are for static evaluations of the exact DFT-relaxed slabs. Even so, the MAE and MedAE of MACE-OMat-0 on $\gamma$ remains small at ~7-12% of the mean (104 $meV/Å^2$) and median (88 $meV/Å^2$) of the DFT surface energies. We therefore conclude that the inclusion of off-equilibrium bulk configurations during training helps to mitigate energetic differences between surface energies of DFT and FP equilibrium structures despite lingering differences between the DFT and FP PES.

To further evaluate the learned PES, we compared relaxations starting from two distinct configurations: the unrelaxed, initially cleaved surface structure (“initial” state) and the DFT-relaxed equilibrium surface structure (“final” state). By comparing the surface energies resulting from these two relaxations, shown in **Figure 5** for MACE-OMat-0, we assessed whether the relaxation trajectories are robust against differences in starting configuration.

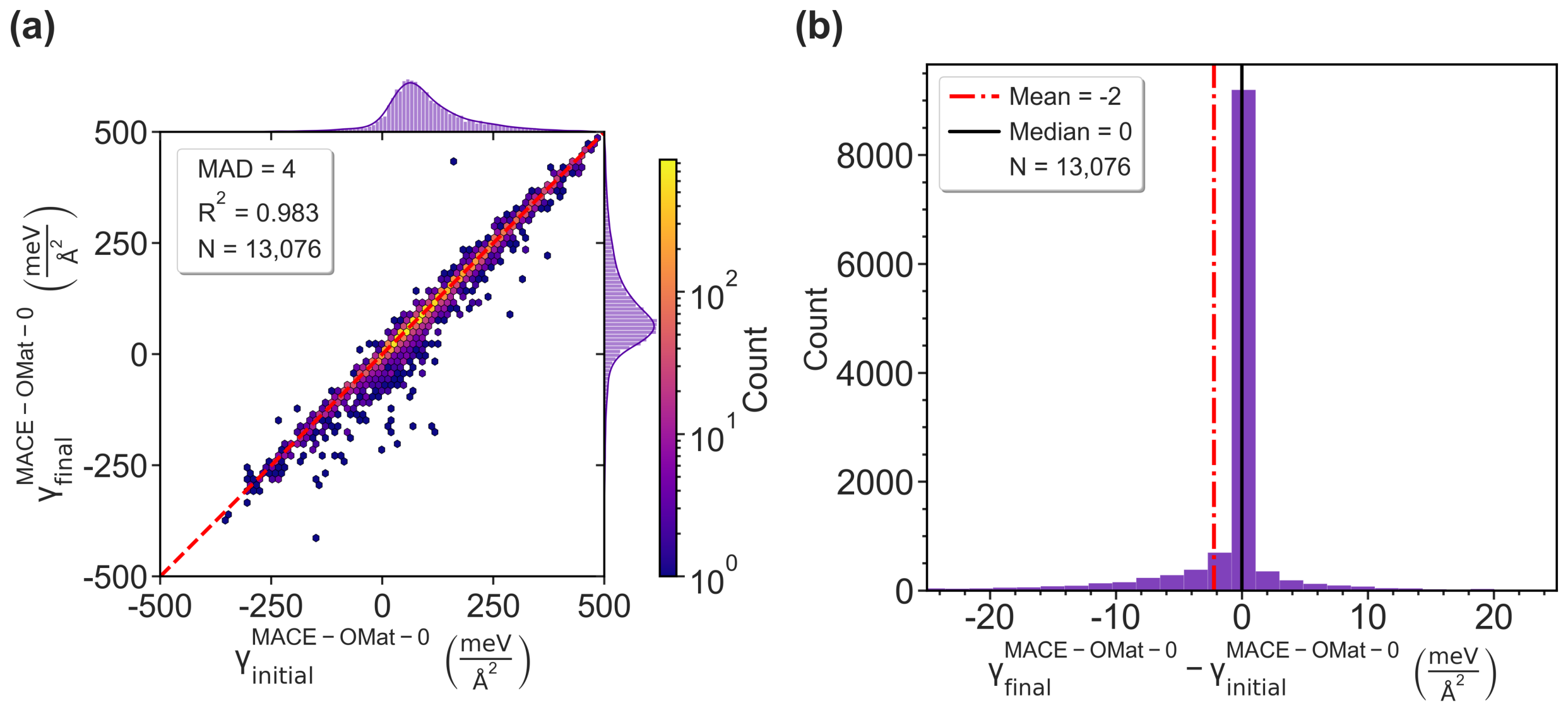

**Figure 5: a)** Parity plot comparing the relaxed $\gamma$ for MACE-OMat-0 when starting from a DFT-relaxed equilibrium surface structure (final) vs. an unrelaxed surface structure (initial). The red dashed line indicates when $\gamma$ is equivalent between the two starting configurations. Hexagons are colored based on the number of points that fall within that bin. Histograms with kernel density estimates are shown on the top or right of their respective axes. The mean absolute difference (MAD), $R^2$, and number of points (N) are displayed in the legend. **b)** A histogram of differences in relaxed surface energies starting from the final compared to the initial starting structures. The mean (red dot-dashed line), median (black solid line), and number of points (N) are displayed in the legend.

In **Figure 5a**, we compare the relaxed $\gamma$ starting from the final or initial state and find, in general, there is a high degree of linear correlation and low MAD. The accompanying residual distribution, shown in **Figure 5b**, is tightly centered around zero and confirms that both relaxations converge to nearly identical energetic minima on the FP PES. This degree of agreement suggests that the FP equilibrium structure is robust with respect to these starting configurations, though the relaxed $\gamma$ is similarly underpredicted relative to DFT. The energetic agreement between relaxations, together with the large FP force errors we observed in **Figure 2a**, indicates that the DFT equilibrium structure is not preserved as a local minimum on the FP PES, and the FPs instead optimize towards a different minimum.

### 3.3 Surface Phase Diagram Predictions

While $\gamma$ errors characterize FP performance on isolated terminations, practical applications rely on surface phase diagrams that compare the stability of competing terminations to determine which is thermodynamically stable at a given set of conditions. To systematically probe the quality of FP surface phase diagrams, we modeled $\gamma$ as a linear function with respect to oxygen chemical potential, $\gamma(\mu_{\mathrm{O}}) = \Gamma_{\mathrm{O}}\mu_{\mathrm{O}} + \gamma_{\mathrm{cleavage}}$, where the slope ($\Gamma_{\mathrm{O}}$) is defined by the surface oxygen density relative to the parent bulk stoichiometry (**Section 2.1.2**). The phase stability boundary between two competing surfaces occurs at a critical oxygen chemical potential ($\mu_{\mathrm{O}}^{\mathrm{crit}}$) where their respective surface energy lines intersect (**Equation 9**). We computed the error in FP phase boundaries as the difference in critical chemical potentials, $\Delta\mu_{\mathrm{O}}^{\mathrm{crit}} = \mu_{\mathrm{O,FP}}^{\mathrm{crit}} - \mu_{\mathrm{O,DFT}}^{\mathrm{crit}}$, to understand the implications of $\gamma$ errors on thermodynamic stability. We computed $\Delta\mu_{\mathrm{O}}^{\mathrm{crit}}$ across all three MACE FPs using FP surface energies following the **Figure 4b** workflow. In **Figure 6a**, we present the distributions of $\Delta\mu_{\mathrm{O}}^{\mathrm{crit}}$ for 18,386 surface phase transitions occurring in the OC22 dataset. MACE-MP-0 exhibits the broadest transition error distribution and largest absolute errors. MACE-MPA-0 exhibits a tighter error distribution and reduced absolute errors relative to MACE-MP-0. MACE-OMat-0 again achieves the highest accuracy with a slightly narrower error distribution relative to MACE-MPA-0. Despite incremental improvements with increasingly diverse datasets, all three FPs exhibit a wide range of errors. The error scale is not only orders of magnitude larger than the $\gamma$ errors observed in **Figure 4a** but also expands well beyond any physically meaningful chemical potential window, which typically spans ~2 eV (**Figure 1**). Interestingly, the distributions shown in **Figure 6a** are zero-centered, suggesting that the underprediction bias observed in relaxed $\gamma$ (**Figure 4a**) does not lead to systematically higher or lower transition chemical potentials.

As discussed in **Section 2.1.2**, accurately predicting surface phase diagrams requires accurate relative cleavage energy predictions as relative cleavage energy errors are scaled by surface oxygen density differences ($|\Delta\Gamma_{\mathrm{O}}|$) (**Equation 12**). In **Figure 6b**, we show the distribution of absolute critical chemical potential errors ($|\Delta\mu_{\mathrm{O}}^{\mathrm{crit}}|$) for MACE-OMat-0 partitioned into low- and high-$|\Delta\Gamma_{\mathrm{O}}|$ regimes. The significant right shift of the low-$|\Delta\Gamma_{\mathrm{O}}|$ error distribution compared with the high-$|\Delta\Gamma_{\mathrm{O}}|$ distribution suggests that it is more challenging to estimate phase transitions between surfaces having similar surface oxygen density. This makes sense intuitively as this requires estimating the intersection of two similarly sloped lines ($\Delta\Gamma_{\mathrm{O}}$ being the slope of $\gamma(\mu_{\mathrm{O}})$). To isolate the effect of $\Delta\Gamma_{\mathrm{O}}$, in **Figure 6c,** we show the corresponding distributions of relative cleavage energy errors ($|\Delta\gamma_{\mathrm{cleavage,DFT}} - \Delta\gamma_{cleavage,FP}|$) and find the opposite trend. Cleavage energies are predicted slightly more accurately for surfaces involved in low-$|\Delta\Gamma_{\mathrm{O}}|$ transitions. By comparing these two panels, we highlight the mathematical sensitivities present in the construction of surface phase diagrams. Since $\Delta\mu_{\mathrm{O}}^{\mathrm{crit}}$ scales inversely with $|\Delta\Gamma_{\mathrm{O}}|$ (**Equation 12**), constructing surface phase diagrams inherently amplifies $|\Delta\gamma_{\mathrm{cleavage,DFT}} - \Delta\gamma_{cleavage,FP}|$ for surfaces with similar $\Gamma_{\mathrm{O}}$. This is confirmed by the low-$|\Delta\Gamma_{\mathrm{O}}|$ transitions, which yield a $2.6\times$ higher median $|\Delta\mu_{\mathrm{O}}^{\mathrm{crit}}|$ despite having a $0.62\times$ lower median $|\Delta\gamma_{\mathrm{cleavage,DFT}} - \Delta\gamma_{cleavage,FP}|$. The longer high-error tail of the low-$|\Delta\Gamma_{\mathrm{O}}|$ error distribution in **Figure 6b** also confirms that near-parallel pairs are responsible for the majority of extreme errors observed in **Figure 6a**. Even so, the overall distribution shapes remain similar between the high and low slope bins. This indicates that while near-parallel surface energy lines are responsible for the largest outliers, both regimes exhibit errors that are significant relative to physically meaningful chemical potential windows ($\sim 2$ eV).

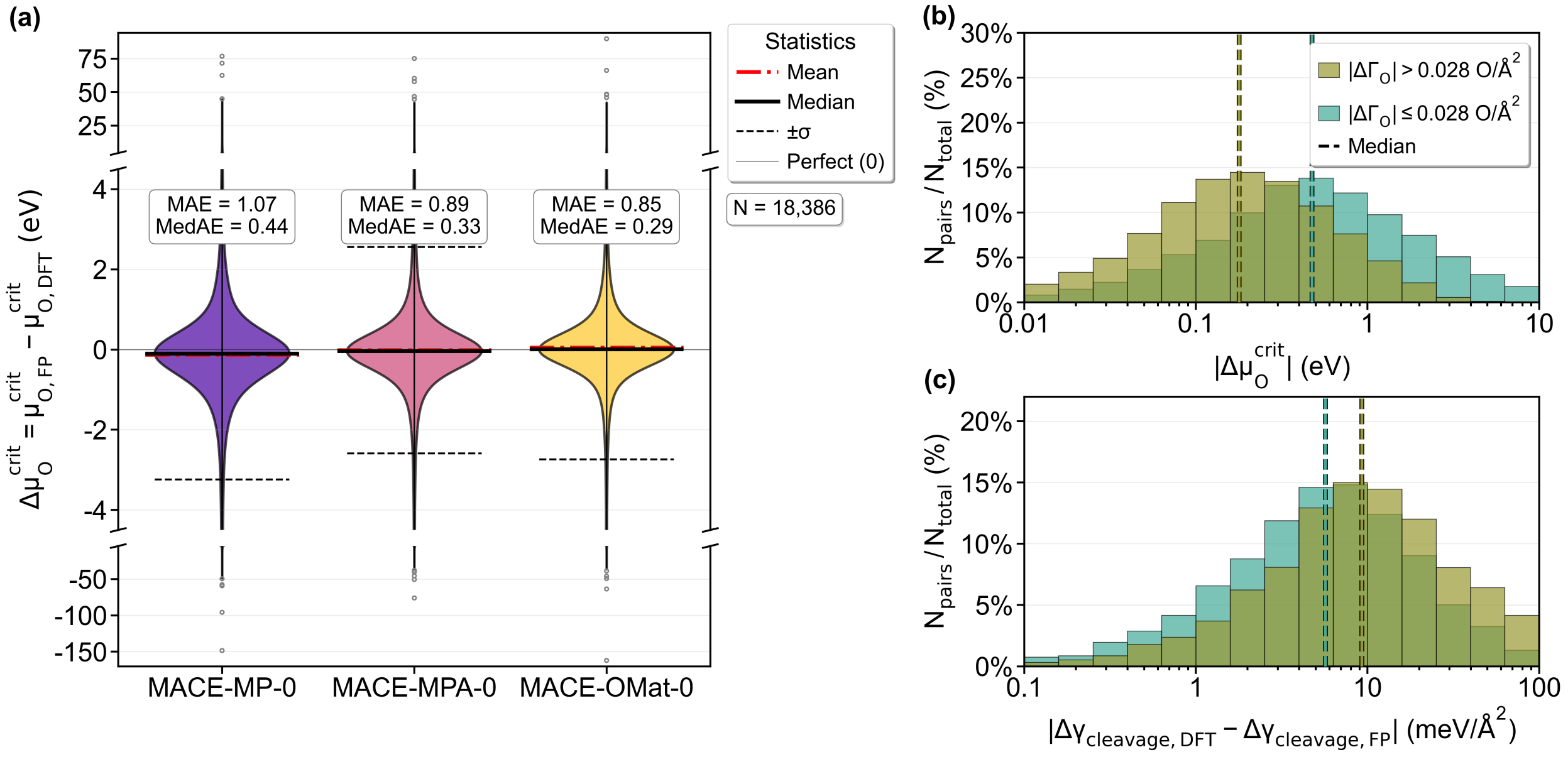

**Figure 6: a)** Residual distributions for $\mu_{\mathrm{O}}^{\mathrm{crit}}$ predicted by MACE FPs trained using MPTraj (MP), MPTraj + Alex (MPA), and OMat. The width of each violin is proportional to the number of data points that exhibit a given error. The mean and median of the residual distributions are indicated by the dot-dashed red line and solid black line respectively, and a distance of one standard deviation from the mean is indicated by the black dashed lines. The mean absolute error (MAE) and median absolute error (MedAE) are shown above each distribution. The number of transition points evaluated (N) is shown below the legend. **b)** Distributions of $|\Delta\mu_{\mathrm{O}}^{\mathrm{crit}}|$ for high surface oxygen density differences ($|\Delta\Gamma_{\mathrm{O}}| > 0.028$ O/Å$^2$) and low surface oxygen density differences ($|\Delta\Gamma_{\mathrm{O}}| \leq 0.028$ O/Å$^2$), as predicted by MACE-OMat-0. **c)** Distributions of $|\Delta\gamma_{cleavage}|$ errors for high surface oxygen density differences ($|\Delta\Gamma_{\mathrm{O}}| > 0.028$ O/Å$^2$) and low surface oxygen density differences ($|\Delta\Gamma_{\mathrm{O}}| \leq 0.028$ O/Å$^2$), as predicted by MACE-OMat-0. In both histogram panels, median values are indicated by the dashed lines, and each histogram contains ~9,200 points.

To translate $\Delta\mu_{\mathrm{O}}^{\mathrm{crit}}$ into experimentally observable parameters, we mapped them into $p_{\mathrm{O_2}}$ and $T$ space (**Section 2.1.3**). Since $\mu_{\mathrm{O}}$ depends logarithmically on $p_{\mathrm{O_2}}$ (**Equation 3**), errors in $\mu_{\mathrm{O}}^{\mathrm{crit}}$ propagate exponentially into $\frac{p_{\mathrm{O_2,FP}}}{p_{\mathrm{O_2,DFT}}}$ (**Equation 14**). Conversely, $\mu_{\mathrm{O}}$ scales linearly with $T$ through $s_{\mathrm{O}}$ (**Equation 19**). In **Figure 7**, we show the results of mapping $\Delta\mu_{\mathrm{O}}^{\mathrm{crit}}$ onto oxygen pressure ratio and transition temperature errors for each MACE FP, where each curve tracks the cumulative probability of evaluated transition points falling at or below a given $\Delta\mu_{\mathrm{O}}^{\mathrm{crit}}$ threshold. The top *x*-axes correspond to the temperature errors (at a fixed $p_{\mathrm{O_2}}$ of $10^{-9}$ atm) or oxygen pressure ratio (at a fixed $T$ of 1000 K). The fixed pressure and temperature were chosen as they are consistent with ultra-high vacuum (UHV) conditions typical for surface science studies [87].

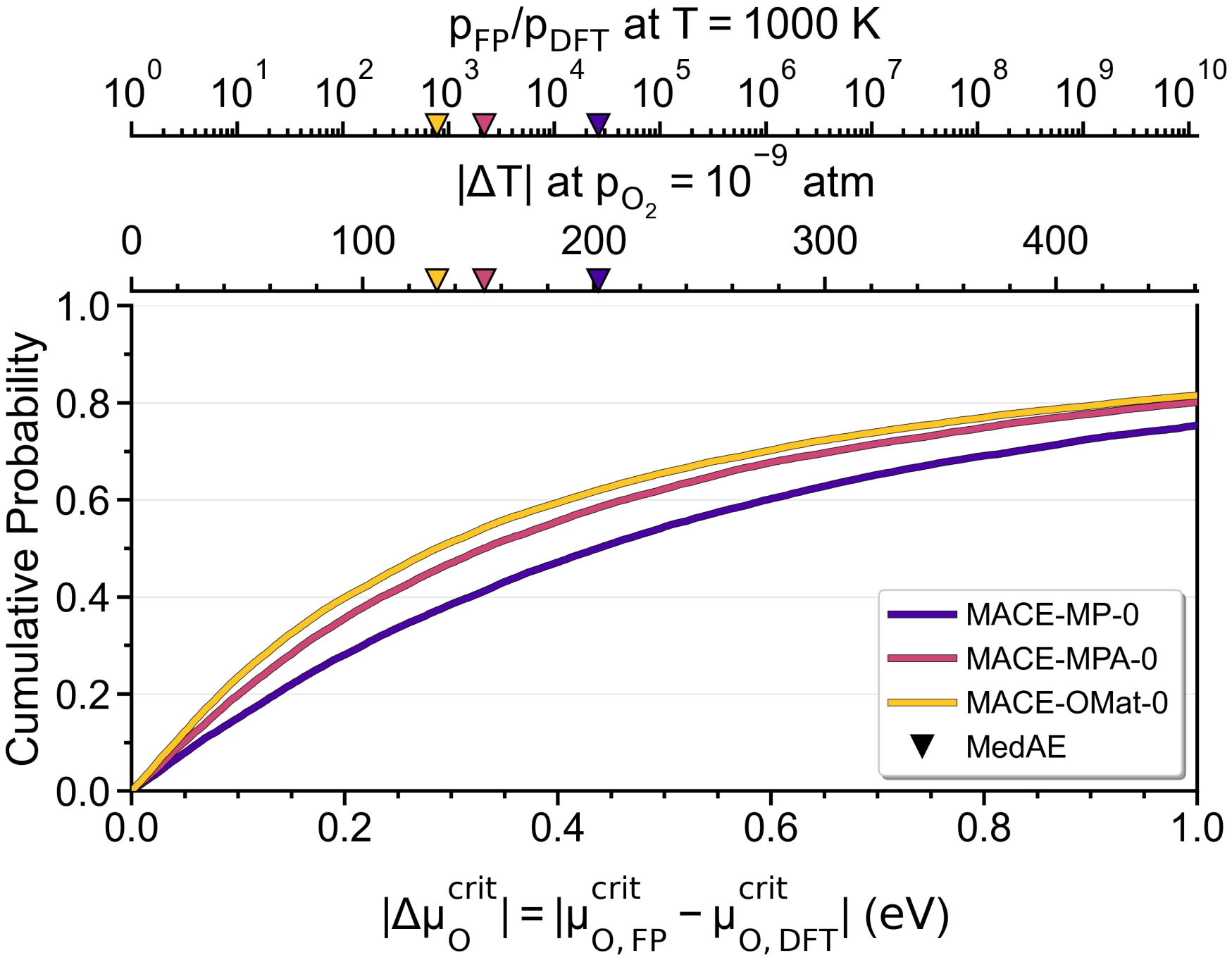

**Figure 7:** Cumulative probability distribution of absolute critical chemical potential errors ($|\Delta\mu_{\mathrm{O}}^{\mathrm{crit}}|$) across MACE FPs. Solid curves track the cumulative fraction of evaluated phase transitions falling at or below a given error threshold. Top *x*-axes represent the transition temperature shifts ($|\Delta T|$, evaluated at a fixed oxygen pressure of $1 \times 10^{-9}$ atm) and transition oxygen pressure ratios ($p_{\mathrm{FP}}/p_{\mathrm{DFT}}$, evaluated at a fixed temperature of 1000 K) across the same error range. Markers along the top axes indicate the median absolute error (MedAE) for each FP.

For $\Delta\mu_{\mathrm{O}}^{\mathrm{crit}} \in [0, 1\ eV]$, the performance of each model on phase transitions tracks with the hierarchy shown in **Figure 6a**. MedAEs in $\Delta\mu_{\mathrm{O}}^{\mathrm{crit}}$ range from 0.29 eV for MACE-OMat-0 to 0.44 eV for MACE-MP-0. Mapping these $\Delta\mu_{\mathrm{O}}^{\mathrm{crit}}$ errors to temperature yields median mispredictions in surface phase transition temperatures ranging from 134 K to 203 K at $p_{\mathrm{O_2}} = 10^{-9}$ atm. Due to the exponential relationship between $\mu_{\mathrm{O}}$ and $p_{\mathrm{O_2}}$, translating these same $\Delta\mu_{\mathrm{O}}^{\mathrm{crit}}$ errors into oxygen partial pressure ratios result in median mispredictions ranging from $8.4 \times 10^2$ to $2.7 \times 10^4$ at 1000 K. Framing these phase transition errors against the operational limits of UHV equipment highlights the practical feasibility of using FPs to guide surface science experiments. Under typical UHV conditions, background oxidant pressures range from ~$10^{-11}$ atm to ~$10^{-8}$ atm and represent a total accessibility window of ~3 orders of magnitude. Consequently, the median $\frac{p_{O_2,FP}}{p_{O_2,DFT}}$ of MACE-OMAT-0 falls slightly below the operational pressure range of common synthesis and characterization techniques, while MACE-MPA-0 and MACE-MP-0 exceed the operational pressure range. In contrast, typical substrate temperatures range from ~300-1200 K, so the corresponding range of median $\Delta T$ represents a smaller fraction (~15-23%) of the accessible experimental temperature range. Importantly, this distinction does not imply that FP-predictions are inherently more accurate for $T$ than for $p_{O_2}$ as these errors reflect the same underlying errors in $\mu_O^{crit}$. The scale of $T$ vs. $p_{O_2}$ errors are a consequence of the linear vs. exponential relationship between $\mu_O$ and these quantities.

## 3.4 Stoichiometric Reconstructions

The previous analysis addresses the ability for FPs to predict the conditions where a surface having one stoichiometry transitions to a surface having a different stoichiometry. To isolate the errors inherent to local geometry changes, we compared the ability for FPs to rank the relative energies of competing stoichiometric reconstructions. Since stoichiometric reconstructions do not contain excess or deficient atoms relative to their bulk references, stability predictions are reduced to a comparison of their relative cleavage energies. To determine if local structural changes degrade FP relative energy rankings, we evaluated both the static predictive performance and relaxation performance of MACE-OMat-0 on four (001) surface reconstructions (cation exchange, checker, stripe, and zigzag) across nine perovskite oxides, shown in **Figure 8**.

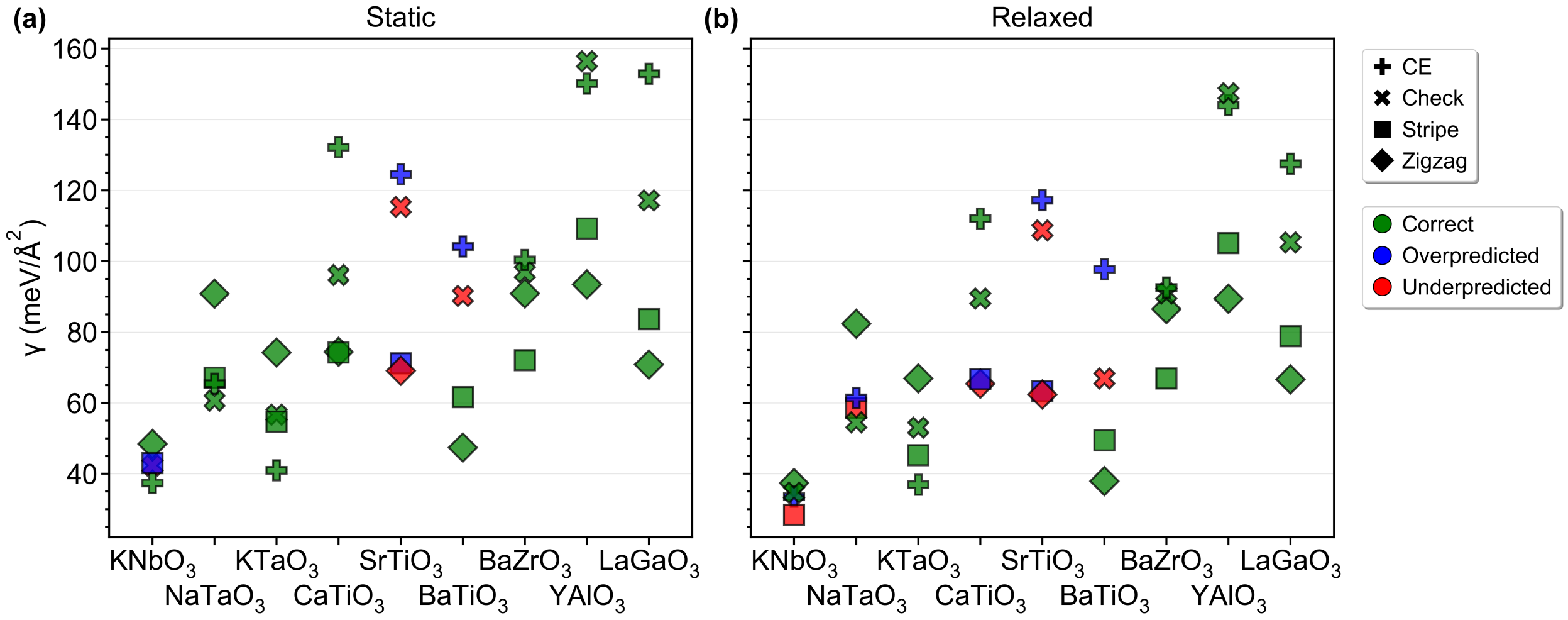

**Figure 8: a)** Static and **b)** relaxed $\gamma$ predictions from the MACE-OMat-0 FP for stoichiometric reconstructions. The shape of each data point indicates the geometry of the reconstructed surface, and the color indicates the ranking accuracy relative to DFT. Green indicates a correct ranking by the model, blue indicates an overprediction, and red indicates an underprediction.

In **Figure 8**, we show MACE-OMat-0 predictions of $\gamma$ across nine perovskite oxides and compared the rankings of static predictions for the DFT equilibrium geometries (**Figure 8a**) with FP equilibrium configurations (**Figure 8b**). In both plots, each unique marker shape represents one of four reconstruction geometries. Marker colors indicate alignment or disagreement with the DFT rankings obtained from [11].

For static predictions (**Figure 8a**), MACE-OMat-0 achieves high fidelity, correctly ranking 78% of the reconstructions and identifying the DFT ground-state reconstruction in 89% of the systems. For relaxation (**Figure 8b**), we observe a systematic underprediction in FP surface energies relative to their static counterparts, which is consistent with the results of **Figure 4a**. Ranking accuracy remains similar with 67% of the reconstructions correctly ranked and 67% of the ground state geometries correctly identified. Incorrect assignments stem almost exclusively from pairwise swaps between near-degenerate configurations (e.g., the zigzag and stripe geometries of $CaTiO_3$). To further test whether undercoordination drives the observed underprediction bias in the FP equilibrium structures, we computed interfacial energies for coherent interfaces built from the same perovskite reconstructions, where each boundary atom remains fully coordinated by the adjacent solid (**Supplemental Information Figure 7**). We observe that restoring coordination in this way largely eliminates the underprediction bias observed when solid/vacuum interfaces are present, further supporting surface undercoordination as the origin of surface energy underprediction. Overall, these results suggest that relative energy rankings at fixed composition remain accurate enough for bulk-trained FPs to provide strong utility in cases such as high-throughput screening, where rapidly identifying plausible low-energy structures takes precedence over resolving near-degenerate energy differences.

## Conclusion

In this work, we assessed the zero-shot transferability of MACE FPs (MACE-MP-0, MACE-MPA-0, MACE-OMat-0) for predicting the thermodynamics of metal oxide surfaces. By benchmarking these models across ~1.35 million surface configurations sourced from the Open Catalyst Project, we systematically evaluated how the nature of bulk training data affects transferability to surface property prediction. Through static evaluations across DFT relaxation pathways, we found that bulk-trained FPs achieve low absolute errors relative to DFT. When using these FPs for relaxation, we observed systematic underpredictions of surface energies for the FP-predicted equilibrium relative to DFT. We found that training data significantly influences the extent of underprediction with MACE-OMat-0 consistently outperforming MACE-MPA-0 and MACE-MP-0. Although FPs relax structures to different minima, we found that the absolute magnitude of surface energy errors remained small relative to DFT.

By extending our analysis to thermodynamic stability predictions, we demonstrated how energetic errors propagate during phase diagram construction. We determined that differences in surface oxygen densities ($\Delta\Gamma_{\mathrm{O}}$) mathematically amplify even modest energy errors, producing significant transition point errors ($\Delta\mu_{\mathrm{O}}^{\mathrm{crit}}$). We observed zero-centered residual distributions that indicated a degree of error cancellation. However, when mapping chemical potential errors onto relevant experimental handles (temperature and oxygen pressure), we found that an exponential pressure dependence and linear temperature dependence led to significant discrepancies between DFT and FP-predicted phase transition temperatures and oxygen pressures.

Evaluating applied surface science problems beyond absolute errors underscores the strong utility of current FPs as well as current limitations. On stoichiometric surface reconstructions, where stability depends only on relative cleavage energies, we found FPs preserve relative energy rankings with high fidelity, supporting their use as powerful, low-cost screening tools for determining low-energy structures prior to DFT refinement. Incorporating non-equilibrium bulk structures improves out-of-distribution performance for all tasks assessed in this work, but reaching the level of accuracy required to precisely guide experiments will likely require the explicit incorporation of surface configurations into large-scale training sets or fine-tuning on targeted surface subsets.

## AI Disclosure

Generative AI tools were used to assist with writing code, identifying relevant literature, editing parts of the manuscript for readability, and creating figures. The authors proposed the research question, developed the core methodology, and analyzed the results. We have reviewed all AI-assisted work and take responsibility for the final content of this work.

## Acknowledgments

KN acknowledges support from the Air Force Office of Scientific Research under award number FA9550-23-F-0014 in the amount of $129,600. CA and CJB acknowledge the funding support of the AFOSR DEPSCoR program under Award No. FA9550-25-1-0291. AJL acknowledges support from the National Science Foundation Graduate Research Fellowship Program under Grant No. 2237827. Any opinions, findings, and conclusions or recommendations expressed in this material are those of the author(s) and do not necessarily reflect the views of the National Science Foundation. The authors acknowledge the Minnesota Supercomputing Institute (MSI) at the University of Minnesota for providing resources that contributed to the research results reported within this paper.

## Data Availability

The data and code that support the findings of this article are openly available [88].

## References

[1] J. H. Sinfelt, Role of surface science in catalysis, Surf. Sci. 500, 923 (2002).

[2] H. Kroemer, Nobel Lecture: Quasielectric fields and band offsets: teaching electrons new tricks, Rev. Mod. Phys. 73, 783 (2001).

[3] X. Zhou, Q. Shen, Y. Wang, Y. Dai, Y. Chen, and K. Wu, Surface and interfacial sciences for future technologies, Natl. Sci. Rev. 11, nwae272 (2024).

[4] J. B. Goodenough and Y. Kim, Challenges for Rechargeable Li Batteries, Chem. Mater. 22, 587 (2010).

[5] A. Manthiram, A reflection on lithium-ion battery cathode chemistry, Nat. Commun. 11, 1550 (2020).

[6] H.-J. Freund, The Surface Science of Catalysis and More, Using Ultrathin Oxide Films as Templates: A Perspective, J. Am. Chem. Soc. 138, 8985 (2016).

[7] D. P. Kumah, J. H. Ngai, and L. Kornblum, Epitaxial Oxides on Semiconductors: From Fundamentals to New Devices, Adv. Funct. Mater. 30, 1901597 (2020).

[8] K. Reuter and M. Scheffler, Composition, structure, and stability of $RuO_2(110)$ as a function of oxygen pressure, Phys. Rev. B 65, 3 (2001).

[9] J. Timmermann et al., IrO2 Surface Complexions Identified through Machine Learning and Surface Investigations, Phys. Rev. Lett. 125, 206101 (2020).

[10] Y. Mochizuki, H.-J. Sung, T. Gake, and F. Oba, Chemical Trends of Surface Reconstruction and Band Positions of Nonmetallic Perovskite Oxides from First Principles, Chem. Mater. 35, 2047 (2023).

[11] J. Zhang, Z. Wu, and F. Polo-Garzon, Recent Developments in Revealing the Impact of Complex Metal Oxide Reconstruction on Catalysis, ACS Catal. 13, 15393 (2023).

[12] G. Wulff, XXV. Zur Frage der Geschwindigkeit des Wachsthums und der Auflösung der Krystallflächen, Z. Krist. - Cryst. Mater. 34, 449 (1901).

[13] C. Herring, Some Theorems on the Free Energies of Crystal Surfaces, Phys. Rev. 82, 87 (1951).

[14] A. Navrotsky, Nanoscale Effects on Thermodynamics and Phase Equilibria in Oxide Systems, ChemPhysChem 12, 2207 (2011).

[15] J. A. Venables, G. D. T. Spiller, and M. Hanbucken, Nucleation and growth of thin films, Rep. Prog. Phys. 47, 399 (1984).

[16] P. Raybaud, M. Digne, R. Iftimie, W. Wellens, P. Euzen, and H. Toulhoat, Morphology and Surface Properties of Boehmite (γ-AlOOH): A Density Functional Theory Study, J. Catal. 201, 236 (2001).

[17] P. Havu, V. Blum, V. Havu, P. Rinke, and M. Scheffler, Large-scale surface reconstruction energetics of Pt(100) and Au(100) by all-electron density functional theory, Phys. Rev. B 82, 161418 (2010).

[18] H. Perron, C. Domain, J. Roques, R. Drot, E. Simoni, and H. Catalette, Optimisation of accurate rutile TiO2 (110), (100), (101) and (001) surface models from periodic DFT calculations, Theor. Chem. Acc. 117, 565 (2007).

[19] J. Rogal, K. Reuter, and M. Scheffler, Thermodynamic stability of PdO surfaces, Phys. Rev. B 69, 075421 (2004).

[20] X.-G. Wang, W. Weiss, Sh. Shaikhutdinov, M. Ritter, M. Petersen, F. Wagner, R. Schlögl, and M. Scheffler, The Hematite (α-Fe2O3) (0001) Surface: Evidence for Domains of Distinct Chemistry, Phys. Rev. Lett. 81, 1038 (1998).

[21] A. M. Kolpak, D. Li, R. Shao, A. M. Rappe, and D. A. Bonnell, Evolution of the Structure and Thermodynamic Stability of the BaTiO3(001) Surface, Phys. Rev. Lett. 101, 036102 (2008).

[22] T. Wang, J. Jelic, D. Rosenthal, and K. Reuter, Exploring Pretreatment–Morphology Relationships: Ab Initio Wulff Construction for RuO2 Nanoparticles under Oxidising Conditions, ChemCatChem 5, 3398 (2013).

[23] G. Binnig, H. Rohrer, Ch. Gerber, and E. Weibel, (7×7) Reconstruction on Si(111) Resolved in Real Space, Phys. Rev. Lett. 50, 120 (1983).

[24] R. Bliem et al., Subsurface cation vacancy stabilization of the magnetite (001) surface, Science 346, 1215 (2014).

[25] S. Gerhold, Z. Wang, M. Schmid, and U. Diebold, Stoichiometry-driven switching between surface reconstructions on SrTiO3(001), Surf. Sci. 621, L1 (2014).

[26] R. Jacobs et al., A practical guide to machine learning interatomic potentials – Status and future, Curr. Opin. Solid State Mater. Sci. 35, 101214 (2025).

[27] V. L. Deringer, M. A. Caro, and G. Csányi, Machine Learning Interatomic Potentials as Emerging Tools for Materials Science, Adv. Mater. 31, 1902765 (2019).

[28] K. Noordhoek and C. J. Bartel, Accelerating the prediction of inorganic surfaces with machine learning interatomic potentials, Nanoscale 16, 6365 (2024).

[29] V. L. Deringer, A. P. Bartók, N. Bernstein, D. M. Wilkins, M. Ceriotti, and G. Csányi, Gaussian Process Regression for Materials and Molecules, Chem. Rev. 121, 10073 (2021).

[30] Y. Zuo et al., Performance and Cost Assessment of Machine Learning Interatomic Potentials, J. Phys. Chem. A 124, 731 (2020).

[31] L. Chanussot et al., Open Catalyst 2020 (OC20) Dataset and Community Challenges, ACS Catal. 11, 6059 (2021).

[32] J. Timmermann, Y. Lee, C. G. Staacke, J. T. Margraf, C. Scheurer, and K. Reuter, Data-efficient iterative training of Gaussian approximation potentials: Application to surface structure determination of rutile IrO2 and RuO2, J. Chem. Phys. 155, 244107 (2021).

[33] T. Gao and J. R. Kitchin, Modeling palladium surfaces with density functional theory, neural networks and molecular dynamics, Catal. Today 312, 132 (2018).

[34] B. Deng, P. Zhong, K. Jun, J. Riebesell, K. Han, C. J. Bartel, and G. Ceder, CHGNet as a pretrained universal neural network potential for charge-informed atomistic modelling, Nat. Mach. Intell. 5, 9 (2023).

[35] M. K. Horton et al., Accelerated data-driven materials science with the Materials Project, Nat. Mater. 24, 1522 (2025).

[36] J. Schmidt, T. F. T. Cerqueira, A. H. Romero, A. Loew, F. Jäger, H.-C. Wang, S. Botti, and M. A. L. Marques, Improving machine-learning models in materials science through large datasets, Mater. Today Phys. 48, 101560 (2024).

[37] L. Barroso-Luque, M. Shuaibi, X. Fu, B. M. Wood, M. Dzamba, M. Gao, A. Rizvi, C. L. Zitnick, and Z. W. Ulissi, Open Materials 2024 (OMat24) Inorganic Materials Dataset and Models, arXiv:2410.12771.

[38] A. D. Kaplan, R. Liu, J. Qi, T. W. Ko, B. Deng, J. Riebesell, G. Ceder, K. A. Persson, and S. P. Ong, A Foundational Potential Energy Surface Dataset for Materials, arXiv:2503.04070.

[39] I. Batatia, D. P. Kovács, G. N. C. Simm, C. Ortner, and G. Csányi, MACE: Higher Order Equivariant Message Passing Neural Networks for Fast and Accurate Force Fields, arXiv:2206.07697.

[40] C. Chen and S. P. Ong, A universal graph deep learning interatomic potential for the periodic table, Nat. Comput. Sci. 2, 718 (2022).

[41] B. M. Wood et al., UMA: A Family of Universal Models for Atoms, arXiv:2506.23971.

[42] S. Batzner, A. Musaelian, L. Sun, M. Geiger, J. P. Mailoa, M. Kornbluth, N. Molinari, T. E. Smidt, and B. Kozinsky, E(3)-equivariant graph neural networks for data-efficient and accurate interatomic potentials, Nat. Commun. 13, 1 (2022).

[43] Y. Lysogorskiy, A. Bochkarev, and R. Drautz, Graph atomic cluster expansion for foundational machine learning interatomic potentials, Npj Comput. Mater. 12, 114 (2026).

[44] H. Yang et al., MatterSim: A Deep Learning Atomistic Model Across Elements, Temperatures and Pressures, arXiv:2405.04967.

[45] M. Neumann, J. Gin, B. Rhodes, S. Bennett, Z. Li, H. Choubisa, A. Hussey, and J. Godwin, Orb: A Fast, Scalable Neural Network Potential, arXiv:2410.22570.

[46] B. Rhodes, S. Vandenhaute, V. Šimkus, J. Gin, J. Godwin, T. Duignan, and M. Neumann, Orb-v3: Atomistic Simulation at Scale, arXiv:2504.06231.

[47] I. Batatia et al., A Foundation Model for Atomistic Materials Chemistry, arXiv:2401.00096.

[48] Y.-L. Liao and T. Smidt, Equiformer: Equivariant Graph Attention Transformer for 3D Atomistic Graphs, arXiv:2206.11990.

[49] Y.-L. Liao, B. Wood, A. Das, and T. Smidt, EquiformerV2: Improved Equivariant Transformer for Scaling to Higher-Degree Representations, https://arxiv.org/abs/2306.12059v2.

[50] X. Fu, B. M. Wood, L. Barroso-Luque, D. S. Levine, M. Gao, M. Dzamba, and C. L. Zitnick, Learning Smooth and Expressive Interatomic Potentials for Physical Property Prediction, arXiv:2502.12147.

[51] J. Riebesell, R. E. A. Goodall, P. Benner, Y. Chiang, B. Deng, G. Ceder, M. Asta, A. A. Lee, A. Jain, and K. A. Persson, Matbench Discovery -- A Framework to Evaluate Machine Learning Crystal Stability Predictions, arXiv:2308.14920.

[52] B. Deng, Y. Choi, P. Zhong, J. Riebesell, S. Anand, Z. Li, K. Jun, K. A. Persson, and G. Ceder, Overcoming Systematic Softening in Universal Machine Learning Interatomic Potentials by Fine-Tuning, arXiv:2405.07105.

[53] T. Warford, F. L. Thiemann, and G. Csányi, Better without U: Impact of Selective Hubbard U Correction on Foundational MLIPs, https://arxiv.org/abs/2601.21056v1.

[54] A. Loew, D. Sun, H.-C. Wang, S. Botti, and M. A. L. Marques, Universal Machine Learning Interatomic Potentials Are Ready for Phonons, arXiv:2412.16551.

[55] B. Focassio, L. P. M. Freitas, and G. R. Schleder, Performance Assessment of Universal Machine Learning Interatomic Potentials: Challenges and Directions for Materials’ Surfaces, ACS Appl. Mater. Interfaces 17, 13111 (2025).

[56] A. Mehdizadeh and P. Schindler, Surface stability modeling with universal machine learning interatomic potentials: a comprehensive cleavage energy benchmarking study, AI Sci. 1, 025002 (2025).

[57] I. Batatia et al., A Foundation Model for Atomistic Materials Chemistry, arXiv:2401.00096.

[58] R. Tran, Z. Xu, B. Radhakrishnan, D. Winston, W. Sun, K. A. Persson, and S. P. Ong, Surface energies of elemental crystals, Sci. Data 3, 1 (2016).

[59] A. V. Shapeev, Moment Tensor Potentials: A Class of Systematically Improvable Interatomic Potentials, Multiscale Model. Simul. 14, 1153 (2016).

[60] P. Schindler, E. R. Antoniuk, G. Cheon, Y. Zhu, and E. J. Reed, Discovery of Stable Surfaces with Extreme Work Functions by High-Throughput Density Functional Theory and Machine Learning, Adv. Funct. Mater. 34, 2401764 (2024).

[61] N. D. Lang and W. Kohn, Theory of Metal Surfaces: Charge Density and Surface Energy, Phys. Rev. B 1, 4555 (1970).

[62] E. Prodan and W. Kohn, Nearsightedness of electronic matter, Proc. Natl. Acad. Sci. 102, 11635 (2005).

[63] W. Kohn, Density Functional and Density Matrix Method Scaling Linearly with the Number of Atoms, Phys. Rev. Lett. 76, 3168 (1996).

[64] P. W. Tasker, The stability of ionic crystal surfaces, J. Phys. C Solid State Phys. 12, 4977 (1979).

[65] J. Goniakowski, F. Finocchi, and C. Noguera, Polarity of oxide surfaces and nanostructures, Rep. Prog. Phys. 71, 016501 (2007).

[66] C. Noguera, Polar oxide surfaces, J. Phys. Condens. Matter 12, R367 (2000).

[67] A. Grisafi and M. Ceriotti, Incorporating long-range physics in atomic-scale machine learning, J. Chem. Phys. 151, 204105 (2019).

[68] T. W. Ko, R. Liu, A. R. Mishra, Z. Yu, J. Qi, and S. P. Ong, A Linear-Scaling, Charge-Aware Foundation Potential for Atomistic Simulations, arXiv:2511.07249.

[69] T. W. Ko, J. A. Finkler, S. Goedecker, and J. Behler, A fourth-generation high-dimensional neural network potential with accurate electrostatics including non-local charge transfer, Nat. Commun. 12, 398 (2021).

[70] D. M. Anstine, R. Zubatyuk, and O. Isayev, AIMNet2: a neural network potential to meet your neutral, charged, organic, and elemental-organic needs, Chem. Sci. 16, 10228 (2025).

[71] M. U. Maruf, S. Kim, and Z. Ahmad, Equivariant Machine Learning Interatomic Potentials with Global Charge Redistribution, J. Phys. Chem. Lett. 16, 9078 (2025).

[72] D. S. King, D. Kim, P. Zhong, and B. Cheng, Machine learning of charges and long-range interactions from energies and forces, Nat. Commun. 16, 8763 (2025).

[73] R. Tran et al., The Open Catalyst 2022 (OC22) Dataset and Challenges for Oxide Electrocatalysts, ACS Catal. 13, 3066 (2023).

[74] Compilation of Thermochemical Data, in Thermochemical Data of Pure Substances (John Wiley & Sons, Ltd, 1995), pp. 33–34.

[75] A. Jain, Formation enthalpies by mixing GGA and GGA+U calculations, Phys. Rev. B 84, (2011).

[76] Fairchem/DATASET.Md at Oc22 · Facebookresearch/Fairchem, https://github.com/facebookresearch/fairchem/blob/oc22/DATASET.md.

[77] S. P. Ong, S. Cholia, A. Jain, M. Brafman, D. Gunter, G. Ceder, and K. A. Persson, The Materials Application Programming Interface (API): A simple, flexible and efficient API for materials data based on REpresentational State Transfer (REST) principles, Comput. Mater. Sci. 97, 209 (2015).

[78] A. Jain et al., Commentary: The Materials Project: A materials genome approach to accelerating materials innovation, APL Mater. 1, 011002 (2013).

[79] G. Kresse and J. Furthmüller, Efficient iterative schemes for ab initio total-energy calculations using a plane-wave basis set, Phys. Rev. B 54, 11169 (1996).

[80] G. Kresse and J. Furthmüller, Efficiency of ab-initio total energy calculations for metals and semiconductors using a plane-wave basis set, Comput. Mater. Sci. 6, (1996).

[81] G. Kresse and D. Joubert, From ultrasoft pseudopotentials to the projector augmented-wave method, Phys. Rev. B 59, 1758 (1999).

[82] P. E. Blöchl, Projector augmented-wave method, Phys. Rev. B 50, 17953 (1994).

[83] J. P. Perdew, K. Burke, and M. Ernzerhof, Generalized Gradient Approximation Made Simple, Phys. Rev. Lett. 77, 3865 (1996).

[84] Open-Catalyst-Dataset/Ocdata/Oc22_dataset/Oc22_oxides.Py at 23cdca3e7f14f6f5d8c3971ef2dbdcdba9dfeee3 · Open-Catalyst-Project/Open-Catalyst-Dataset, https://github.com/Open-Catalyst-Project/Open-Catalyst-Dataset/blob/23cdca3e7f14f6f5d8c3971ef2dbdcdba9dfeee3/ocdata/oc22_dataset/oc22_oxides.py.

[85] S. L. Dudarev, G. A. Botton, S. Y. Savrasov, C. J. Humphreys, and A. P. Sutton, Electron-energy-loss spectra and the structural stability of nickel oxide: An LSDA+U study, Phys. Rev. B 57, 1505 (1998).

[86] W. Sun and G. Ceder, Efficient creation and convergence of surface slabs, Surf. Sci. 617, 53 (2013).

[87] D. G. Schlom, L.-Q. Chen, X. Pan, A. Schmehl, and M. A. Zurbuchen, A Thin Film Approach to Engineering Functionality into Oxides, J. Am. Ceram. Soc. 91, 2429 (2008).

[88] Bartel-Group/FP-Surface-Benchmarking, https://github.com/Bartel-Group/FP-Surface-Benchmarking.

# Supplementary Information

# Evaluating foundational machine learning interatomic potentials on solid-state surface thermodynamics

Kyle Noordhoek[1], Christopher Akiki[1], Armand J. Lannerd[1], and Christopher J. Bartel[1*]

[1] University of Minnesota-Twin Cities, Department of Chemical Engineering and Materials Science, Minneapolis, MN 55455

* correspondence to cbartel@umn.edu

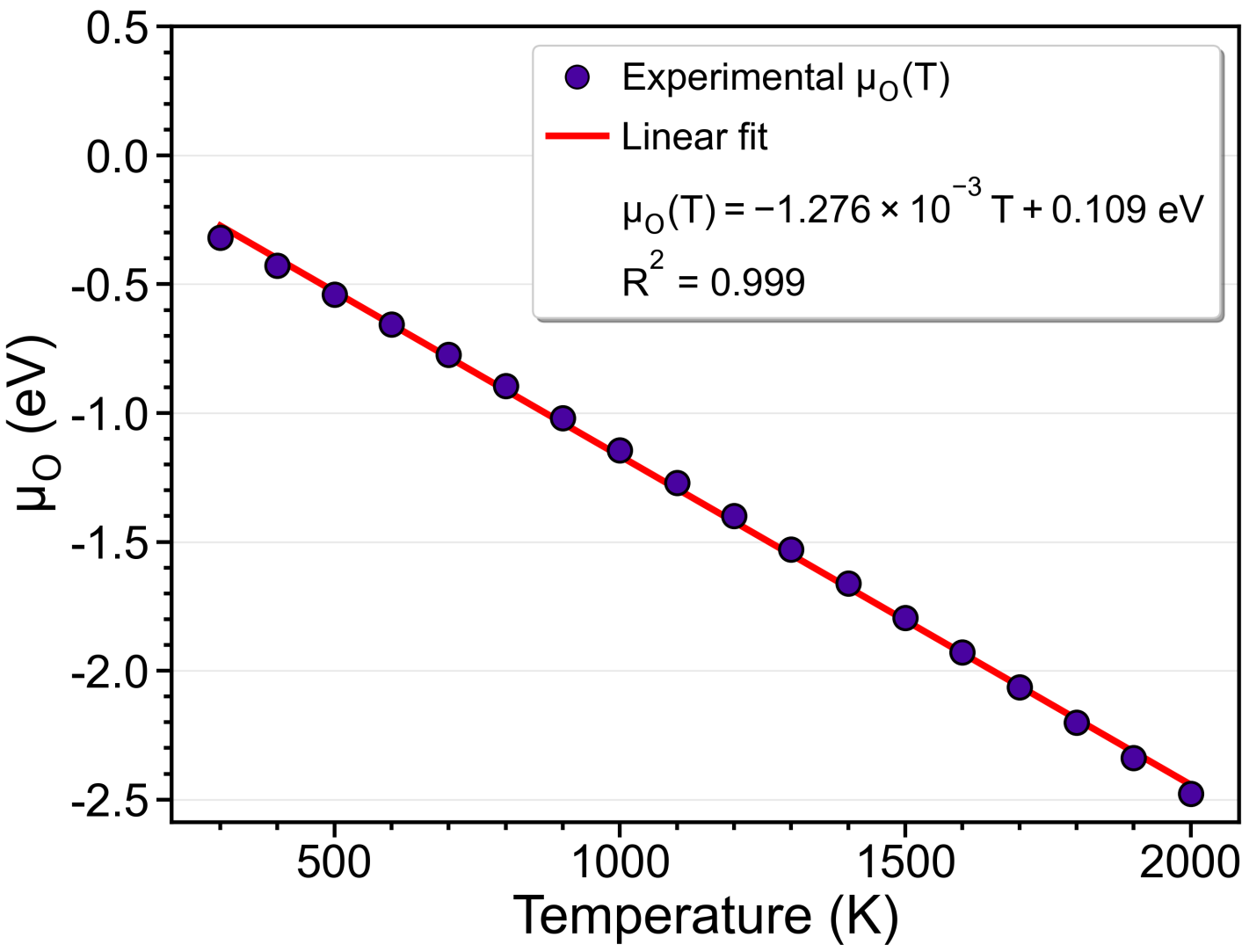

**Figure 1.** Experimental thermochemical data for the temperature dependent chemical potential of oxygen, $\mu_o(T)$. Purple points denote the experimentally measured chemical potential, and the solid red line shows a linear fit. The slope of the linear fit was used to approximate $-s_O\left(T, p^o_{O_2}\right)$ in the main text. Data was obtained from Ref. [1].

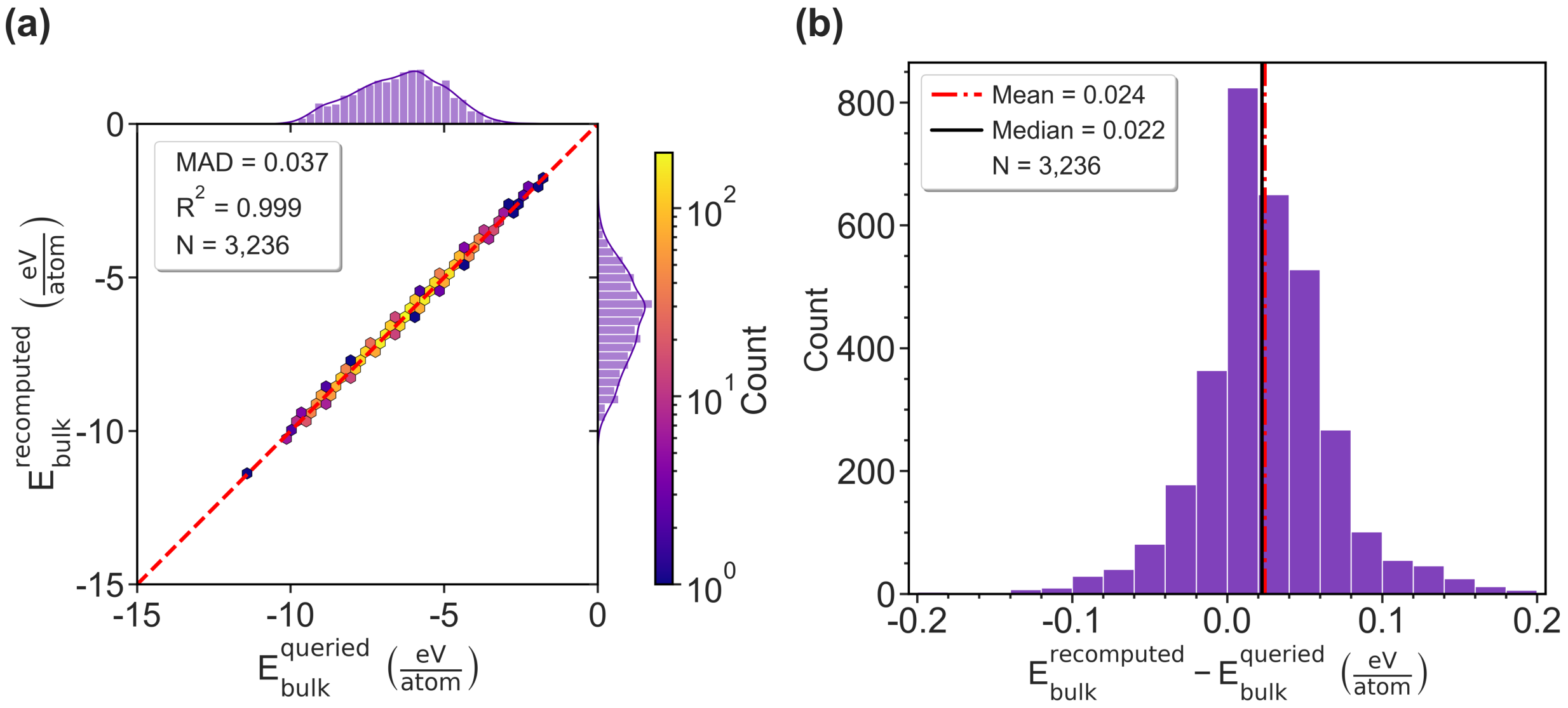

**Figure 2: a)** Parity plot comparing recomputed $E_{bulk}$ using OC22 compatible settings to $E_{bulk}$ obtained from querying the Materials Project. The red dashed line indicates a 1:1 correlation. Hexagons are colored based on the number of points which fall withing each bin. Kernel density estimations are shown on the top or right of the respective axis. The mean absolute difference (MAD), $R^2$, and number of points (N) are displayed in the legend. **b)** Residual distribution for $E_{bulk}$ of the reoriented and standard unit cells. The mean (red dot-dashed line) and median (black solid line) are displayed in the legend. Three structures were omitted from this comparison as GGA energies were not available from Materials Project.

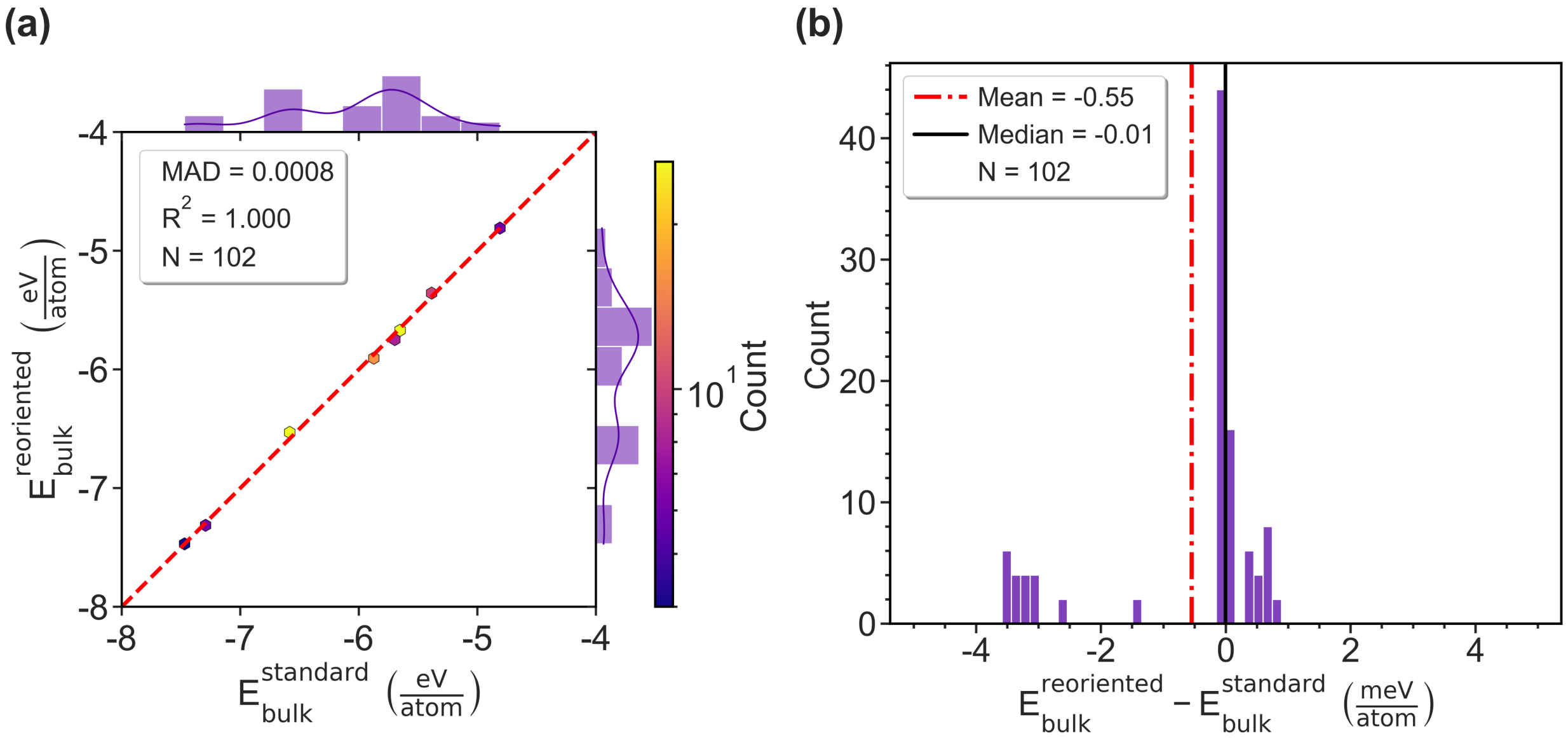

**Figure 3: a)** Parity plot comparing $E_{bulk}$ of reoriented unit cells to $E_{bulk}$ of standard unit cells. The red dashed line indicates a 1:1 correlation. Hexagons are colored based on the number of points which fall withing each bin. Kernel density estimations are shown on the top or right of the respective axis. The mean absolute difference (MAD), $R^2$, and number of points (N) are displayed in the legend. **b)** Residual distribution for $E_{bulk}$ of the reoriented and standard unit cells. The mean (red dot-dashed line) and median (black solid line) are displayed in the legend.

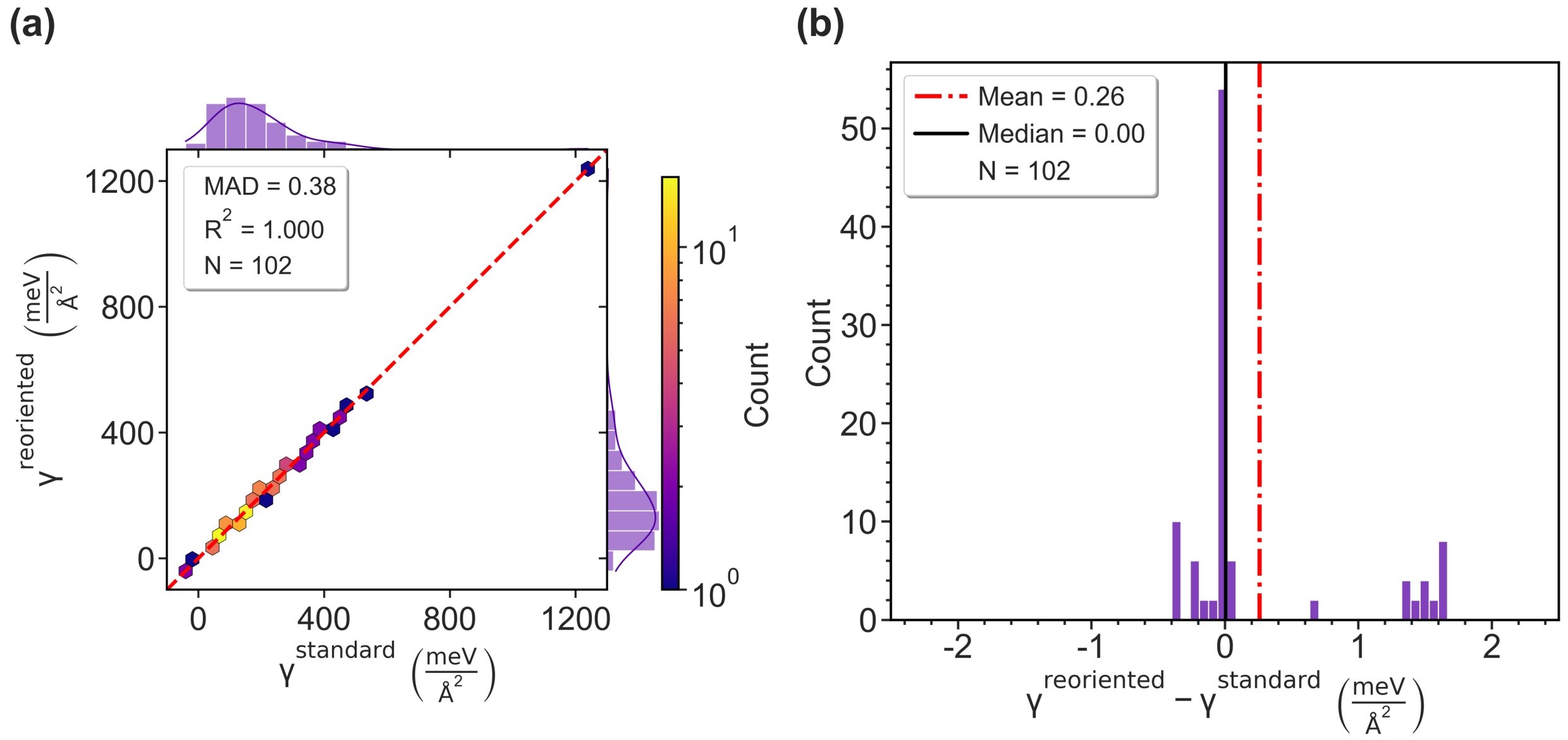

**Figure 4: a)** Parity plot comparing the $\gamma$ of slabs using reoriented bulk unit cells as reference to $\gamma$ of slabs using standard bulk unit cells as reference. The red dashed line indicates a 1:1 correlation. Hexagons are colored based on the number of points which fall withing each bin. Kernel density estimations are shown on the top or right of the respective axis. The mean absolute difference (MAD), $R^2$, and number of points (N) are displayed in the legend. **b)** Residual distribution for $\gamma$ when using reoriented and standard bulk unit cells as reference. The mean (red dot-dashed line) and median (black solid line) are displayed in the legend.

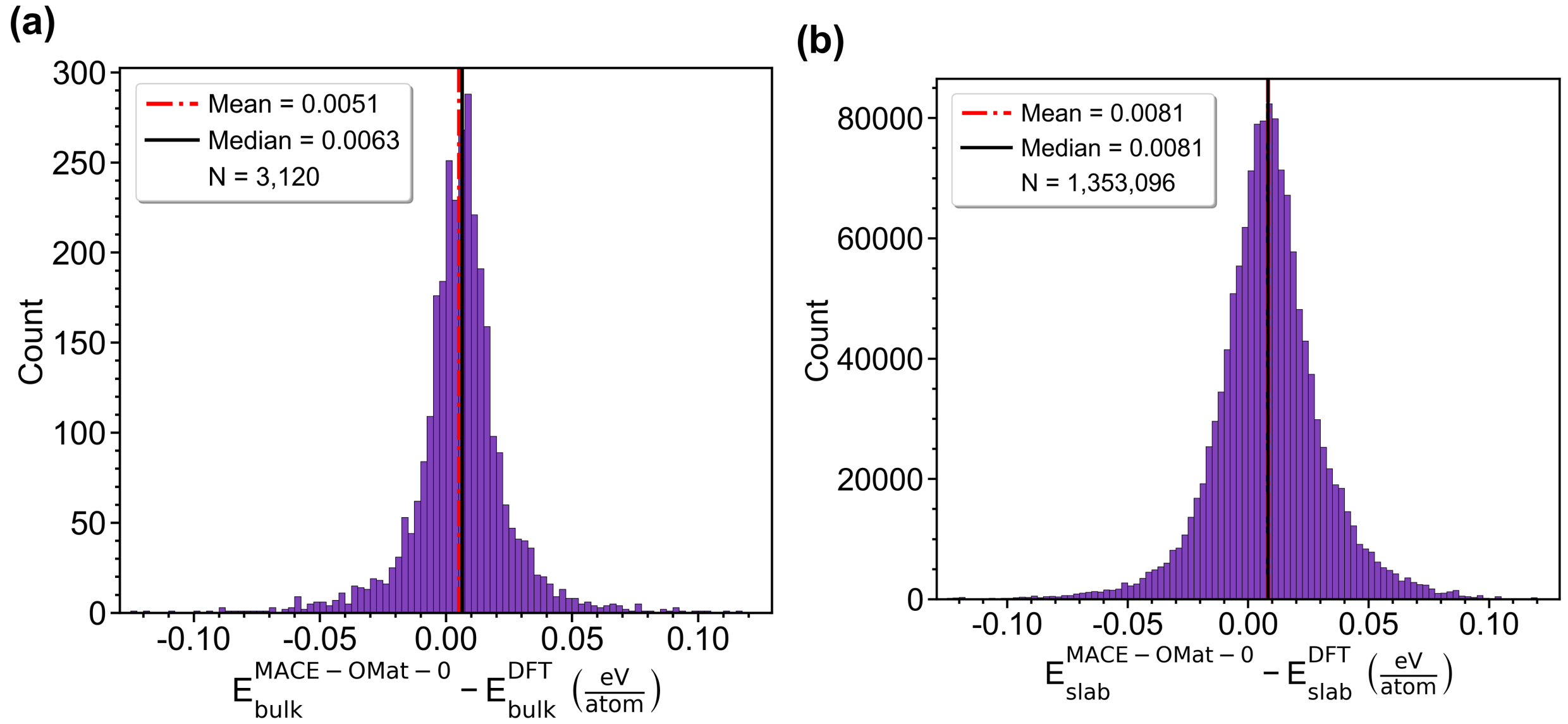

**Figure 5**: **a)** Residual distribution for MACE-OMat-0 static predictions of $E_{bulk}$. The mean (red dot-dashed line), median (black solid line), and number of points (N) are displayed in the legend. **b)** Residual distribution for MACE-OMat-0 static predictions of $E_{slab}$.

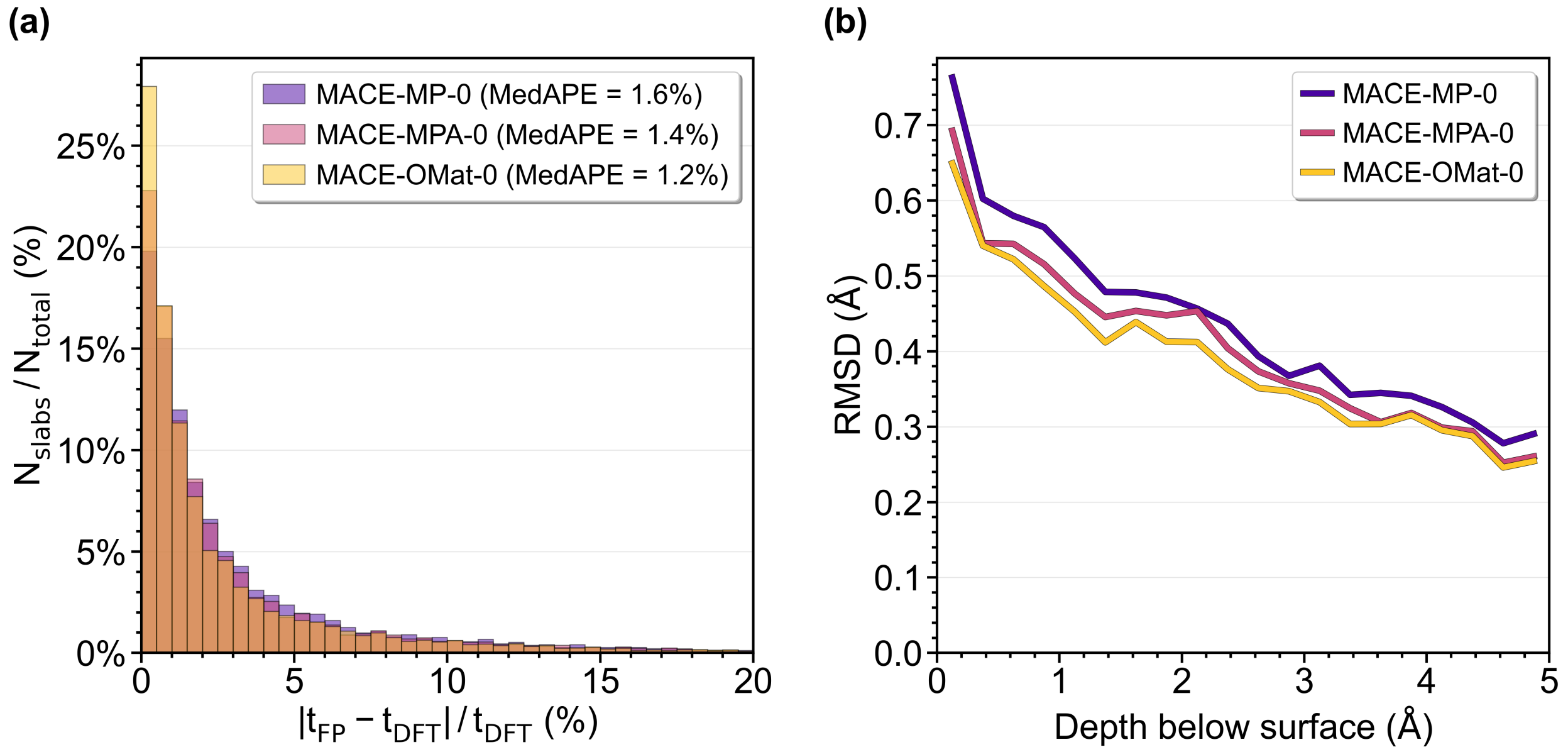

**Figure 6**: **a)** Histograms of absolute percentage error in slab thickness ($|t_{FP} - t_{DFT}|/t_{DFT}$) relative to DFT reference structures, with median absolute percentage errors (MedAPE) indicated in the legend. **b)** Root-mean-square displacement (RMSD) of relaxed atomic coordinates as a function of depth below the surface (Å).

## Interfacial Thermodynamics and Generation of Interface Structures

Interfaces provide an interesting test case for isolating the origin of surface-energy prediction errors, as they exhibit low symmetry relative to the bulk while retaining full atomic coordination. In this work, we model interfaces as two materials of the same crystal system and Miller index that form a fully periodic iso-structural interface. In such a model, one material, which we refer to as the film, is assumed to be elastically strained to adopt the in-plane lattice parameters of the other, hereby referred to as the substrate. The interfacial energy, normalized by area $A$, is then given by:

$$\gamma_{\text{interfacial}} = \frac{1}{2A}\left(E_{\text{film/sub}} - N_{\text{film}}E_{\text{film}}^{\text{strained, bulk}} - N_{\text{sub}}E_{\text{sub}}^{\text{bulk}}\right) \tag{19}$$

where $E_{\text{film/sub}}$ is the 0 K total internal energy of the interface structure, $N_{\text{film}}$ and $N_{\text{sub}}$ are the number of atoms belonging to the film and substrate regions of the interface respectively, $E_{\text{film}}^{\text{strained, bulk}}$ is the bulk energy per atom of the film strained to the in-plane lattice parameters of the substrate, and $E_{\text{sub}}^{\text{bulk}}$ is the bulk energy per atom of the substrate. The interfacial energy is analogous to surface energy in that it quantifies the excess energy associated with forming a boundary between two solids, rather than a boundary between a solid and vacuum.

Interface structures were generated from the $Pm\bar{3}m$ polymorphs of the perovskite oxides outlined in **Section 2.4.3** of the main text, except for $YAlO_3$ where no $Pm\bar{3}m$ polymorph is available through the Materials Project. We performed DFT relaxations on all conventional-cell bulk polymorphs using VASP [2,3] and the PAW method [4,5] within the generalized gradient approximation (GGA) using the PBE exchange-correlation functional [6] and a plane wave energy cutoff of 520 eV. We employed a Γ-centered k-point mesh corresponding to a minimum reciprocal-space spacing of 0.22 $Å^{-1}$. We set convergence criteria to $10^{-6}$ eV for electronic optimizations and 0.03 eV/Å for ionic relaxations.

Interfaces were constructed by selecting a relaxed material as the substrate, applying a $[1 \times 1 \times 14]$ supercell transformation, and replacing the cations above the interfacial midplane with the symmetrically equivalent cations of the target film. In this construction, the film region of the interface is coherently strained because it adopts the in-plane lattice parameters of the substrate region. The resulting interface structures were subsequently relaxed with a Γ-centered $[6 \times 6 \times 1]$ k-point mesh, with the in-plane lattice parameters held fixed and only the out-of-plane lattice parameter and internal atomic coordinates allowed to relax. Strained film reference structures were relaxed under identical cell constraints using a Γ-centered k-point mesh corresponding to a minimum reciprocal-space spacing of 0.22 $Å^{-1}$. In total, this procedure yielded 81 distinct interface structures, of which 65 converged successfully with DFT and were used in the following interfacial energy analysis.

For the FP evaluation of these interfaces, we use our best performing model on surface energies, namely, MACE-OMat-0. We omit the static prediction on DFT-relaxed interfaces and instead perform only the relaxation workflow previously detailed for surfaces (**Section 2.4.1**). For these interfaces generated from FP-relaxed substrate structures, partitioning at the geometric midplane occasionally produced compositions differing slightly from those obtained from the corresponding DFT-relaxed interfaces due to small differences in the equilibrium structures predicted by FP and DFT. In such cases, the partitioning scheme was adjusted by moving the position of the interface plane to preserve the same film and substrate compositions as those of the corresponding DFT-generated interface structures.`

By comparing the resulting interfacial energies directly to DFT-calculated values, we can determine if the restoration of full atomic coordination at the interface corrects the systematic underprediction previously reported for undercoordinated surfaces. In **Figure 7a**, we show a parity plot of the relaxed interfacial energy predictions of MACE-OMat-0 across 65 coherent perovskite oxide heterostructures. In **Figure 7b**, we show the residuals of these interfacial energy predictions.

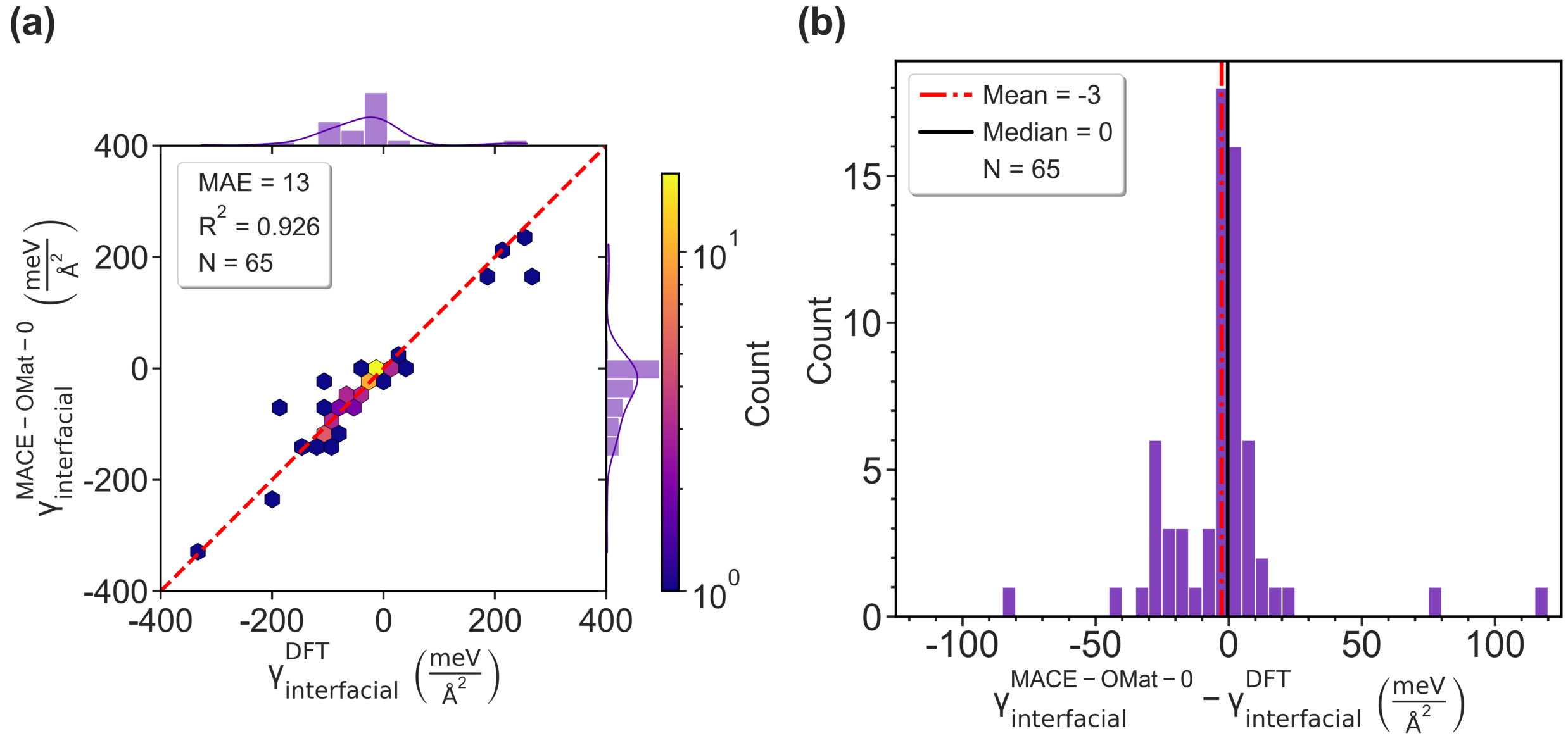

**Figure 7: a)** Parity plot comparing $\gamma_{interfacial}$ of MACE-OMat-0 and DFT-computed $\gamma_{interfacial}$. The red dashed line indicates a 1:1 correlation. Hexagons are colored based on the number of points which fall within each bin. **b)** Residual histogram of the difference between MACE-OMat-0 predicted and DFT-computed $\gamma_{interfacial}$. The black line represents the median and the red dashed line represents the mean.

The parity plot depicts a strong linear correlation between MACE-OMat-0 and DFT, with a low MAE and MedAE. The residual error distribution is zero-centered, as characterized by the mean and median error both falling near zero. This zero-centered behavior directly contrasts with the pronounced, systematic underprediction bias observed for FP-relaxed surfaces containing solid/vacuum interfaces. From these results, we conclude that removing the vacuum interface effectively eliminated the systematic bias, leaving atomic undercoordination as the primary source of FP bias in structures containing solid/vacuum interfaces.

[1] Compilation of Thermochemical Data, in Thermochemical Data of Pure Substances (John Wiley & Sons, Ltd, 1995), pp. 33–34.

[2] G. Kresse and J. Furthmüller, Efficient iterative schemes for ab initio total-energy calculations using a plane-wave basis set, Phys. Rev. B 54, 11169 (1996).

[3] G. Kresse and J. Furthmüller, Efficiency of ab-initio total energy calculations for metals and semiconductors using a plane-wave basis set, Comput. Mater. Sci. 6, (1996).

[4] G. Kresse and D. Joubert, From ultrasoft pseudopotentials to the projector augmented-wave method, Phys. Rev. B 59, 1758 (1999).

[5] P. E. Blöchl, Projector augmented-wave method, Phys. Rev. B 50, 17953 (1994).

[6] J. P. Perdew, K. Burke, and M. Ernzerhof, Generalized Gradient Approximation Made Simple, Phys. Rev. Lett. 77, 3865 (1996).